\documentclass[%
article,
superscriptaddress,
 amsmath,amssymb,twocolumn,
 aps,pre]{revtex4-2}

\usepackage{graphicx}
\usepackage{dcolumn}
\usepackage{bm}
\usepackage{hyperref}
\usepackage{placeins}
\usepackage{hyperref}
\hypersetup{
    hidelinks,
    colorlinks=true,
    citecolor=blue,
    linkcolor=blue,
    urlcolor=blue,
    }
\usepackage{amsmath}
\usepackage{amssymb}
\usepackage{gensymb}
\usepackage{mathtools}
\def\0{^{(0)}}
\def\1{^{(1)}}
\def\2{^{(2)}}
\def\sgn{\mathrm{sgn}}

\def\cR{\mathcal{R}}
\def\cL{\mathcal{L}}

\def\bbV{\mathbb{V}}
\usepackage[normalem]{ulem} 
\usepackage{soul}
\usepackage{comment}
\usepackage{cancel}
\usepackage[dvipsnames]{xcolor}
\definecolor{crimson}{RGB}{220,20,60}
\definecolor{darkgreen}{RGB}{0,130,50}
\definecolor{mix}{RGB}{40,100,20}

\usepackage{cleveref}
\crefname{equation}{Eq.}{Eqs.}
\Crefname{equation}{Equation}{Equations}

\begin{document}


\title{Pulse-assisted 
interstate switching in 
fluctuating systems}

\author{Nitay Ben-Shachar}
 \email{nshachar@caltech.edu}
\affiliation{Department of Physics, California Institute of Technology, Pasadena, CA 91125, USA}
\author{Rebecca J. Rousseau}
 \email{rjrousseau@uchicago.edu}
\affiliation{Department of Physics, California Institute of Technology, Pasadena, CA 91125, USA}
\affiliation{James Franck Institute, The University of Chicago, Chicago, IL 60637, USA}
\author{Michael L. Roukes}
 \email{roukes@caltech.edu}
\affiliation{Department of Physics, California Institute of Technology, Pasadena, CA 91125, USA}
\author{M. I. Dykman} \email{dykmanm@msu.edu}
\affiliation{Department of Physics and Astronomy, Michigan State University, East Lansing, MI 48824, USA}

\date{\today}

\begin{abstract}
    Fluctuation-induced switching between coexisting metastable states plays an important role in various physical, chemical, and biological systems. 
    A force pulse can exponentially enhance the switching probability. We develop a theory that allows us to find the logarithm of this probability in overdamped systems. It extends the conventional real-time instanton formulation to allow for the pulse-induced breaking of the continuous time-translation symmetry. The results show an exponentially strong dependence of the switching probability on the pulse shape and intensity. Even for short pulses, the dependence of the  switching activation energy on the pulse strength displays a singular behavior. The results provide a means for selective pulse detection and explain selective control of activated switching by force pulses. 
    \end{abstract}

\maketitle

\section{Introduction}
\label{sec:intro}

Fluctuation-driven switching between coexisting metastable states is ubiquitous in nanomechanical devices, Josephson junction circuits, chemical and biological systems at the molecular level, and stochastic population models, to give just a few examples \cite{Touchette2009,Vijay2009,Dykman2012a,Bertini2015,Assaf2017,Bressloff2021,Kamenev2023}. In these diverse contexts, switching occurs via rare, often noise-induced large fluctuations that drive a system across an effective potential barrier separating long-lived states. 
 The ``bottleneck'' of  switching  is escape from the initially occupied metastable state. In what follows we use the terms ``switching probability'' and  ``escape probability'' interchangeably. Such a probability is typically exponentially small in the inverse noise intensity~\cite{Kramers1940}. This makes escape (switching) events strongly sensitive to any perturbation that alters the system's fluctuation dynamics.  

Although escape  is a random event, when it occurs the system is most likely to move along a well-defined trajectory in phase space. This trajectory, often called the most probable escape path (MPEP) \cite{Maier1993}, corresponds to the optimal realization of the noise driving escape, i.e., to the optimal fluctuation that minimizes a certain  functional describing the system's stochastic dynamics \cite{Onsager1953,Machlup1953,Freidlin1988}. This functional  evaluated along the MPEP gives the effective activation energy of escape, and its ratio  to the characteristic noise intensity sets the exponent of the switching probability. The MPEP has been observed directly in analog simulations and experiments across a range of systems \cite{Dykman1992d,Arrayas1998,Hales2000,Chan2008a,Gladrow2021}.

Applying a control force can exponentially enhance switching probabilities by cooperating with the optimal fluctuation that leads to escape~\cite{Smelyanskiy1997}. For a relatively weak force, this effect is captured by the logarithmic susceptibility. In this case, the force does work on the system as it moves along the MPEP, thereby lowering the activation energy for escape. The logarithmic susceptibility quantifies this response, determining the change in the logarithm of the switching rate, which is proportional to the force amplitude~\cite{Smelyanskiy1997b,Vugmeister1997a}. Beyond linear response, thermal escape has been considered in the presence of periodic forces of arbitrary amplitude and frequency~\citep{Smelyanskiy1999, Lehmann2000, Maier2001a,Dykman2005a}, and for adiabatic forces that vary slowly over the relaxation time of the system, cf.~\cite{Garg1995a}.

In many settings, however, the effective applied force takes the form of a pulse that is \emph{not} weak, and linearized theory no longer applies. A sufficiently strong pulse reshapes the system's phase portrait and can even eliminate the barrier separating metastable states in the effective potential landscape. If the potential barrier is restored -- or never fully destroyed -- before the system has deterministically switched states (a process that takes time), switching can still occur, but only through noise. This is reminiscent of dithering and stochastic resonance in threshold systems~\cite{Wiesenfeld1994,Gingl1995}. Compared to noise-induced switching with no pulse applied, by substantially modifying the potential landscape, a strong pulse reshapes the optimal escape trajectory and increases the escape probability. 

Generally, in a noise-driven system, escape from a metastable state can be possible without a pulse, but the time needed for such a spontaneous fluctuation would  be prohibitively long. While a pulse does not make escape certain -- it remains a random event -- it does make escape far more likely within an observation window centered about the pulse. 

An important example of pulse-driven interstate switching arises in biochemical networks, where ligand binding or photon absorption can trigger an energetic cascade that alters a protein's conformation to a distinct functional state, thus inducing a switch in cell activity~\cite{Monod:1965,Koshland:1966,Frauenfelder:1991}. Such allosteric switches are fundamental regulators of fluctuating biological networks across scales, ranging from multistable gene circuits to visual phototransduction and bacterial chemo- and phototaxis~\cite{Rousseau2026,YangRousseauMahdavi2026,Tu2023,Schoenlein_rhodop,Herrou2011}.

In this paper, we develop a theory of escape for a noise-driven system subject to a force pulse. We consider a simple model of an overdamped system with Gaussian white noise. This model applies to a range of biological systems and broadly to systems near saddle-node or pitchfork bifurcation points, including periodically driven systems
\cite{Dykman1979b,Dykman1980,Knobloch1983,Graham1987a,Dykman2005a}. Escape near bifurcation points in periodically driven nanomechanical and Josephson junction-based systems  has been observed in both classical and quantum settings~ \cite{Aldridge2005,Siddiqi2005,Stambaugh2006,Chan2007,Vijay2009,Venstra2013,Defoort2015,Dolleman2019}. In the classical regime, the noise intensity in such systems is determined by temperature, whereas in the quantum limit, it is determined by the  appropriately scaled Planck constant.

An important insight into the effect of a pulse on escape follows from recognizing that the pulse breaks the time-translation symmetry. Without a pulse, an outburst of noise leading to escape can occur at any time. With a pulse, the  noise outburst  synchronizes with the pulse. Moreover, the temporal shape of this outburst depends on the temporal shape of the pulse itself. 

Formally, the problem of escape in the presence of a pulse reduces to minimizing the functional that determines the probability density of noise realizations subject to the constraint that the appropriate realization leads to escape. However, because of the broken time-translation symmetry, the corresponding functional explicitly depends on time, which complicates the analysis. We develop a general formulation of this problem and obtain explicit values of the effective activation energies of escape for several pulse shapes. Unexpectedly, we find that under smooth variation of the pulse, these values can change sharply, which echoes the behavior characteristic of first- and second-order phase transitions.

In Section~\ref{sec:formulation} we formulate the problem of thermally-assisted escape in the presence of a force pulse. We map the calculation of the logarithm of the escape probability on the problem of minimizing the action of a noise-free classical Hamiltonian system with the time-dependent Hamiltonian. This action determines the activation energy of switching. In Section~\ref{sec:weakFinst} we consider the effects of weak pulses on the activation energy and the leading-order deformation of the MPEP. An analysis of the effect of short pulses is presented in Section~\ref{sec:sharp_pulses}. It demonstrates that the activation energy can display singularities reminiscent of the  first- and second-order phase transitions. In Section~\ref{sec:extended_pulses} we turn to pulses of finite duration, using the square pulse as a tractable model. Finally, in Section~\ref{sec:intertial} we discuss the effects of weak inertia on the activation energy. Section~\ref{sec:conclusions} presents the discussion of the results and their potential relevance to  biological systems.

\section{General formulation}\label{sec:formulation}

\begin{figure}
    \centering
    \includegraphics{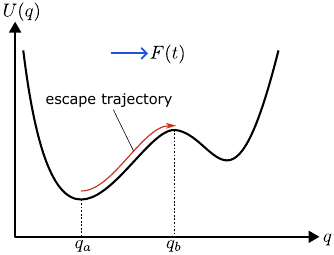}
    \caption{Sketch of escape  of an overdamped Brownian particle from a stable state at the minimum of the potential $U(q)$ at $q=q_a$ past the (unstable) local maximum at $q=q_b$. The system is subject to a control force pulse $F(t)$.
    }
    \label{fig:schematic}
\end{figure}

We consider the effect of pulsed modulation on the escape rate for the simplest model, an overdamped Brownian particle. The particle has coordinate $q$ and is described by the Langevin equation
\begin{align}
    \label{eq:eom}
    \dot{q} + U'(q) - F(t) = \xi(t),
\end{align}
where $U$ is the potential, $F(t)$ is an applied control force pulse, and $\xi(t)$ denotes weak white Gaussian noise with intensity $D$, $\langle\xi(t)\xi(t')\rangle = 2D\,\delta(t-t')$. We are interested in  how the 
particle escapes from a minimum of $U(q)$, which corresponds to a metastable state,  and moves far from it in the presence of the force pulse (see Fig.~\ref{fig:schematic}). We assume that $F(t)$ decays sufficiently rapidly for $t\to \pm\infty$, and does not deterministically force the 
particle to escape.

For weak noise and in the absence of a force, such a system, if initially prepared in the basin of attraction for a given metastable state, will most likely decay to this  state over the characteristic relaxation time $t_r= \mathrm{max}\{1/U''(q_a), 1/|U''(q_b)|\}$ and then will perform small fluctuations about this state. Here, $q_a$ and $q_b$ represent the positions of the potential minimum (the attractor) and the top of the potential barrier (the unstable point) that the particle must overcome in escape. To switch to a different metastable state, the system must be pushed by a sufficiently large outburst of noise $\xi(t)$. For concreteness, we consider escape over a barrier ``to the right of the potential minimum,'' that is, for $q_b > q_a$.

The probability density functional of the noise realization $\xi(t)$ is
\begin{align}
    \label{eq:calP}
        {\cal P} [\xi(t)] = \exp \left[-\frac{1}{4D} \int dt \, \xi^2(t) \right].
\end{align}
We  assume that the noise intensity $D$ is small, it is the small parameter of the theory. This  corresponds to the weak-noise picture described above.  Escape arises primarily from the noise realization that maximizes the functional ${\cal P}$, Eq.~\eqref{eq:calP}, subject to the constraint on $\xi(t)$ imposed by the interrelation Eq.~\eqref{eq:eom} between $\xi(t)$ and the system trajectory $q(t)$. 

The trajectory $q(t)$ most likely followed in escape, i.e., the most probable escape path (MPEP), minimizes the functional \cite{Freidlin1998,Graham1977,Dykman1979b,Maier1993a}
\begin{align}
    \label{eq:calR}
    {\cal R}[q(t)] = & \frac{1}{4} \int d t \, \left[\dot{q} + U'(q) - F(t)\right]^2,
\end{align}
subject to the conditions
\begin{align}
    \lim_{t\to-\infty} q(t) & = q_a, & \lim_{t\to+\infty} q(t) & = q_b.
    \label{eq:optimization_bc}
\end{align}
We can associate $\cal R$ with the action functional of an auxiliary noise-free dynamical system defined by the Lagrangian
\begin{equation}
    \label{eq:MD_Lagrangian}
    L(\dot q,q;t) = \frac{1}{4} [\dot q + U'(q) - F(t)]^2.
\end{equation}
The Hamiltonian of this system is
\begin{align}
    \label{eq:calH}
    \mathcal{H} = p[p-U'(q) + F(t)],
\end{align}
with canonical momentum
\begin{align}
    \label{eq:pDefn}
    p = \frac{1}{2}(\dot{q} + U'(q) - F(t)).
\end{align}
We note that the momentum $p$ gives the realization of the noise that drives the system along the MPEP, $p(t)=\frac{1}{2}[\xi(t)]_\mathrm{MPEP}$.

In the problem of escape assisted by a force pulse, the primary quantity of interest is the probability $P$ of escape over a time interval that is long compared to the system's relaxation time $t_r$ and the pulse duration, but is also small enough that the likelihood of escape in the absence of a force pulse is negligible. This probability is
\begin{align}
    \label{eq:probability}
       P \propto \exp \left(-\frac{R}{D}\right),\quad  R=\min {\mathcal R}[q(t)].
\end{align}
The action $R$ calculated from Eq.~(\ref{eq:calR}) along the MPEP is the effective activation energy of escape.


\subsection{MPEP for a pulse force}\label{sec:eom}

In the absence of a control force, i.e., for $F(t)=0$, a solution to the optimization problem defined in Eqs.~\eqref{eq:calR} and~\eqref{eq:optimization_bc} is an  instanton trajectory. It is  degenerate in time, meaning that the instanton's path from $q_a$ to $q_b$ can be centered at an arbitrary time. 
A control pulse breaks this time-translation symmetry and lifts the time degeneracy, so that the MPEP synchronizes with the pulse. We will be primarily interested in pulses with duration on the order of or shorter than the relaxation time of the system, although the general results are not limited to this case. The boundary conditions for an MPEP synchronized by such a pulse have the form of Eq.~\eqref{eq:optimization_bc}.

Trajectories that provide an extremum to the functional $\cR[q(t)]$, Eq.~\eqref{eq:calR}, satisfy the equation of motion
\begin{align}
    \label{eq:var_eom_q}
&    \ddot{q} -U''(q) U'(q) + U''(q) F(t) - \dot{F}(t) = 0.
\end{align}
The MPEP is specifically given by the solution of Eq.~\eqref{eq:var_eom_q} with the boundary conditions \eqref{eq:optimization_bc} that minimizes $\cR[q(t)]$.  It is this solution, not just an extremum of $\cR[q(t)]$, that determines the effective activation energy $R$ and thus the logarithm of the probability of escape as given by Eq.~\eqref{eq:probability}. 


\section{Instantons for weak forces}\label{sec:weakFinst}

In the absence of forcing, the MPEP $q\0(t)$ is a time-reversed Newtonian trajectory~\citep{Freidlin1988}. As seen from Eqs.~\eqref{eq:var_eom_q} and \eqref{eq:optimization_bc}, it satisfies the equation
\begin{equation}
    \dot{q}^{(0)} = U'(q^{(0)}),\label{eq:qdotU'}
\end{equation}
and lies on the zero-energy manifold $\mathcal{H} = 0$. For the considered geometry, $U'(q)>0$ for $q_a<q<q_b$, and $U'(q_a) = U'(q_b) = 0$.
The action for moving from the potential minimum to the top of the barrier is
\begin{equation}
    R^{(0)} = \int_{-\infty}^{\infty}dt[U'(q^{(0)})]^2 = \int_{q_a}^{q_b}dq\,U'(q)\label{eq:R0} = \Delta U,
\end{equation}
i.e., it is equal to the height of the potential barrier. 

The presence of a weak force perturbs the action, $R = R^{(0)} + \delta R + O(F^2)$, where 
\begin{equation}
    \delta R = -\int_{-\infty}^{+\infty}dt\,F(t)\dot{q}^{(0)}(t-t_0),\label{eq:deltaR}
\end{equation}
with $t_0$ such that the right-hand side of Eq.~\eqref{eq:deltaR} is minimized over $t_0$~\citep{Smelyanskiy1997b}. This is a consequence of the Mel'nikov theorem for perturbation of a heteroclinic trajectory in a Hamiltonian system \cite{Guckenheimer1997}, since  the  instanton $q^{(0)}$ is a heteroclinic trajectory of the Hamiltonian for $F=0$. Intuitively, $-\delta R$ denotes the work done by the force on the system as it moves along the unperturbed MPEP, and the MPEP is timed relative to the pulse so as to maximize this work.

We now consider how a control force, $F(t)$, perturbs the MPEP from the unperturbed trajectory.
For a small-amplitude force, i.e., $|F(t)| \ll \Delta U/|q_b-q_a|$, we expand $q(t)$ about $q\0(t)$ to obtain
\begin{equation}
    q(t) = q^{(0)}(t) + q^{(1)}(t) + q^{(2)}(t) +O(F^3), 
    \label{eq:weakperturb}
\end{equation}
where $q^{(1)} \propto F$ and $q^{(2)}\propto F^2$ are the first-  and second-order corrections to  $q^{(0)}(t)$, respectively.

Substituting Eq.~\eqref{eq:weakperturb} into Eq.~\eqref{eq:var_eom_q}, we find the equation for the first-order correction to the most probable escape trajectory, which reads
\begin{align}
    &\cL[q\1] = \bbV_0(t), \quad \bbV_0(t) = \dot{F}(t) - U''(q^{(0)})F(t), \nonumber\\
    &\cL[Q]=   \ddot{Q} - \Big[U''(q^{(0)})^2 + U'''(q^{(0)})U'(q^{(0)})\Big]Q .
    \label{eq:ddotq1}
\end{align}
To solve, we use variation of parameters, constructing the general solution from the two linearly-independent solutions $q_1(t)$ and $q_2(t)$ of the homogeneous equation $\cL[Q]=0$, 
\begin{equation}
    \begin{aligned}
        &q_1(t) = \dot q\0(t-t_0) = U'(q\0(t-t_0)), \\ 
        &q_2(t) = \dot q\0(t-t_0)\int_{t_b}^t dt' [\dot q\0(t'-t_0)]^{-2},
    \end{aligned}
\end{equation}
where $t_b$ is an arbitrary constant. Since $q_1(t)$ is a bounded solution of the homogeneous equation and $q_2(t)$ diverges as $t\to \pm \infty$, a bounded  solution of Eq.~\eqref{eq:ddotq1} exists only if the forcing term $\mathbb{V}_0(t)$ is orthogonal to $q_1(t)$, as specified by the Fredholm solvability condition
\begin{align}
    \int_{-\infty}^\infty dt \, q_1(t) \bbV_0(t) = 0 . \nonumber
\end{align}
Integrating by parts and taking into account that $q_1(t) = U'(q\0)$, we see that this condition has the form
\begin{align}
    \label{eq:Melnikov}
    \int_{-\infty}^\infty dt \, F(t)\dot q_1(t) = -\frac{d}{dt_0}\int dt \, F(t)\dot q\0(t-t_0) = 0.
\end{align}
The latter equality is the Mel'nikov theorem invoked in Eq.~\eqref{eq:deltaR}.

Since the boundary conditions of Eq.~\eqref{eq:optimization_bc} are satisfied by $q^{(0)}$, the correction $q\1(t)$ must vanish as $t\to \pm\infty$. Taking into account  Eq.~\eqref{eq:Melnikov}, we write the general solution to Eq.~\eqref{eq:ddotq1} as 
\begin{align}
    \label{eq:q1}
    &q\1(t) = q_1(t)\int_{\tau}^t dt'\bbV_0(t') q_1(t') \int_{t'}^t dt'' q_1^{-2}(t'')+ C_1q_1(t). 
\end{align}
Here, we choose $\tau$ so that $F(t) = 0 $ for $t<\tau$, i.e., the pulse starts at $t>\tau$. Then $\bbV_0(t) =0$ for $t<\tau$, and  $q\1(t)$ is independent of $\tau$.

We find  the coefficient $C_1$ from the condition  that the second-order correction in $F$ to the instanton, $q\2(t)$, does not diverge. The equation for this correction is
\begin{align}
    &\cL[q\2] = \bbV_1(t), \quad \bbV_1(t) = - U'''[q^{(0)}(t)]F(t)q\1(t)\nonumber\\
   & +\frac{1}{4}\{\partial_q^3 [U'(q)]^2\}_{q=q^{(0)}(t)} [q^{(1)}(t)]^2. \label{eq:ddotq2}
\end{align}
The solution of the homogeneous equation $\cL[q\2] = 0$ that does not diverge for $t\to \pm\infty$ is again $q_1(t)$. Therefore, the Fredholm solvability condition now reads
\begin{align}
    \label{eq:C_1_condition}
    \int_{-\infty}^\infty dt\, q_1(t)
    \bbV_1(t) = 0.
\end{align}
At first glance, given Eqs.~\eqref{eq:q1} and~\eqref{eq:ddotq2}, this appears to be a quadratic equation for $C_1$. But, taking into account that $q_1(t)=\dot q_0 = U'\bigl(q_0(t)\bigr)$ and that $U'(q) = 0$ for $q=q_a$ and $q=q_b$, one can see that the coefficient of $C_1^2$ in Eq.~\eqref{eq:C_1_condition} is 
\[
-\frac{1}{8} \int_{q_a}^{q_b} dq \frac{d}{dq} [d(U')^2/dq]^2 = 0.
\]
This means that Eq.~\eqref{eq:C_1_condition} is actually a linear equation for $C_1$. Substituting its solution into Eq.~\eqref{eq:q1} determines the linear in $F$ correction to the optimal path, $q^{(1)}$. We note that this correction does not affect the action $R$ at $O(F)$, but shows the deviation of the optimal path from the unperturbed trajectory $\dot q^{(0)} = U'(q^{(0)})$.

Equation~\eqref{eq:q1} shows that the sensitivity to forcing depends nonlocally on the entire history of the forcing. Also, since $\dot{q}^{(0)}(t)$ goes to zero exponentially near the stable and unstable points, the kernel factor $1/(\dot{q}^{(0)})^2$  strongly amplifies the effect of the forcing during this slow motion.

\section{The effects of short pulses} \label{sec:sharp_pulses}

We now consider the MPEP for a short force pulse $F(t)$, with the pulse duration $\Delta t$ small compared to the system relaxation time $t_r$.
We further assume that, as mentioned earlier, the pulse is not strong enough to induce escape without noise, i.e., either the potential barrier is restored before the particle can switch or the amplitude of the force is not sufficiently large to remove the barrier. 

\subsection{Instanton for a short pulse}
\label{subsec:short_dt}

A short pulse is characterized by the impulse
\[J_p = \int dt \, F(t) . \]
For a small pulse duration $\Delta t$, the pulse necessarily has a large amplitude, but $J_p$ is finite. We assume that the pulse is applied over the time interval $t_i \leq t \leq t_f$, with $t_f-t_i=\Delta t\ll t_r$. For $t <t_i$ and $t>t_f$ the optimal trajectory is a time-reversed Newtonian path
\begin{align}
    \label{eq:trn}
        \dot{q} = U'(q) \qquad {\rm for} \; t<t_i \;{\rm and}\; t>t_f.
\end{align}
During a short pulse, to the leading order in the large pulse amplitude  $|F|$, from  Eq.~\eqref{eq:var_eom_q} for $t_i\leq t\leq t_f$ we have
\begin{align}
    \label{eq:short_leading}
    \dot q(t)\approx \dot q_i + F(t) -\int_{t_i}^t dt' F(t') U''\bigl(q(t')\bigr).
\end{align}
From this equation, to the leading order in $|F|$, we get during a short pulse
\begin{align}
    \label{eq:q_ahort}
    q(t) \approx q_i + \int_{t_i}^t dt' F(t').
\end{align}
This allows us to replace $F(t')dt'=dq$ in Eq.~\eqref{eq:short_leading}. Then we find that, to the first order in the pulse duration, 
\begin{align}
\label{eq:q_dot_short}
\dot q(t) \approx \dot q_i +F(t) -U'\bigl(q(t)\bigr) + U'\bigl(q_i\bigr).
\end{align}
Therefore, at $t=t_f$, when the pulse ends,
\begin{subequations}
\label{eq:Qpm_deltaF}
\begin{align}
    &q_f = q_i + J_p,\quad q_i=q(t_i), \quad q_f = q(t_f),\\
    &\dot q_f - \dot q_i = U'\bigl(q_i\bigr) - U'\bigl(q_f\bigr), \\
    &U'\bigl(q_f\bigr) = U'\bigl(q_i\bigr) , \label{eq:Up_deltaF}
\end{align}
\end{subequations}
where Eq.~\eqref{eq:Up_deltaF} is a consequence of the previous equation and the condition $\dot q = U'(q)$ before and after the pulse.

Equations~\eqref{eq:trn} and~\eqref{eq:Qpm_deltaF} determine the MPEP and apply to force pulses of an arbitrary shape. The pulse can be thought of as a delta function with area $J_p$. The result of a short pulse is a jump in $q$ of length $J_p$, as shown in Fig.~\ref{fig:delta_Duffing}(a). The condition Eq.~\eqref{eq:Up_deltaF} is central: it dictates the synchronization of the outburst of noise with the applied pulse. This means that the particle ``jumps'' between the points where $U'(q)$ takes the same value. In the weak-impulse limit, $J_p\ll |q_b-q_a|$, this condition reduces to Eq.~\eqref{eq:Melnikov} and the overall results coincide with those of Sec.~\ref{sec:weakFinst}: the activation energy $R$ linearly decreases with the increasing $J_p$ for small $J_p$.


\subsection{Features of the activation energy for short pulses}
\label{subsec:singular_short_pulse}

The activation energy  in the presence of a short pulse is given by the action $R=\min {\mathcal R}[q(t)]$ calculated from  Eq.~\eqref{eq:calR}. Using the explicit form of $\dot q(t)$ for $t_i\leq t\leq t_f$, we obtain 
\begin{align}
    R\equiv R(J_p) = \Delta U - \left[U\bigl(q_f\bigr)-U\bigl(q_i\bigr)\right] ,
    \label{eq:R_delta}
\end{align}
i.e., the pulse reduces the action by the potential energy that would be gained over the (short) pulse duration. The activation energy $R$ is thus a function of the impulse $J_p$. As we show below, the function $R(J_p)$ may have singularities.


\subsubsection{Escape from a potential well with unimodal $U'(q)$}
\label{subsubsec:monotonic_U''}

We start with the case of escape over a simple potential barrier, where $U'(q)$ has a single maximum. In this case, Eq.~\eqref{eq:Qpm_deltaF} has one solution for a given $J_p$. Therefore, $R(J_p)$ is smooth and decreases monotonically with increasing $J_p$. The maximal value of $J_p$ of interest is the value $J_p^\mathrm{m}$ where the force causes the system to switch without noise, and as seen from the equation of motion \cref{eq:eom}, $J_p^\mathrm{m} = q_b-q_a$.  As $J_p$ approaches  $J_p^\mathrm{m}$, the activation energy $R(J_p)\to 0$. For small $J_p^\mathrm{m} - J_p$ we have
\begin{align}
    \label{eq:near_max_J}
R\approx C_p (J_p-J_p^\mathrm{m})^2, \quad C_p= \frac{1}{2}\,\frac{U''(q_b) U''(q_a)}{U''(q_b) - U''(q_a)}
\end{align}
(note that $U''(q_b)<0$, whereas $U''(q_a)>0$). 
Clearly, $R(J_p)$ falls off as a square of the difference between $J_p$ and  its critical value $J_p^\mathrm{m}$. \Cref{eq:near_max_J} shows the contribution of noise to the activation energy of $J_p$ close to $J_p^\mathrm{m}$.

\begin{figure}
    \centering
    \includegraphics[width=\linewidth]{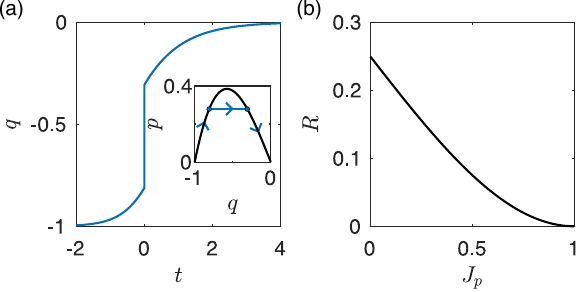}
    \caption{Escape in the Duffing (double-well quartic)  potential assisted by a short pulse. (a) The MPEP subject to a delta-shape pulse at $t=0$ with impulse $J_p=0.5$. The inset shows the MPEP in phase space; the action $R$ is the area under the curve $p(q)$. The black solid line is the MPEP for $F=0$, $p^{(0)}=U'(q^{(0)})$. The blue line shows the pulse-induced jump.  The MPEP follows the blue arrows. (b) The action as a function of the impulse, $J_p$.
    }
    \label{fig:delta_Duffing}
\end{figure}

For the frequently used double-well quartic potential 
\begin{align}
    U(q)=-q^2/2+q^4/4,
    \label{eq:U_Duffing}
\end{align}
often called the Duffing potential, the solution to Eq.~\eqref{eq:Qpm_deltaF} can be obtained in closed form,
\begin{align}
    \label{eq:delta_R_Duffing}
    R_\text{Duffing} = \frac{1}{4} \left(1 - \frac{(4-J_p^2)^{3/2}J_p}{3^{3/2}}\right) \quad (J_p^\mathrm{m} = 1) .
\end{align}
This solution is shown in Fig.~\ref{fig:delta_Duffing}(b).

The reduction in the activation energy  can be visualized using the phase portrait of the MPEP, i.e., by plotting the MPEP on the plane $(q,p)$. In the absence of driving  $p = \dot q$, and the action is the area under the instanton trajectory, $R=\int p\,dq$. Such a trajectory is depicted with the black solid line in Fig.~\ref{fig:delta_Duffing}(a) for the Duffing potential [Eq.~\eqref{eq:U_Duffing}].

The pulse reduces this area as the extremal trajectory jumps from one point on the black line to another, and so the area under the black line between the start and end points of the jump (i.e., between the filled circles in Fig.~\ref{fig:delta_Duffing}(a)) does not contribute to the action.

\subsubsection{Singularities of the activation energy in the general case}
\label{subsec:multipeak_U'}

\begin{figure}
    \centering
    \includegraphics[width=\linewidth] {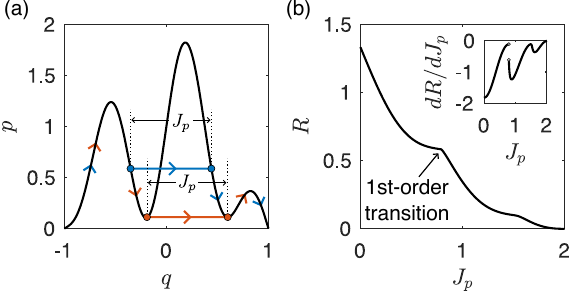}
    \caption{Escape assisted by a delta-shape pulse in the potential~\eqref{eq:deltaPulse_U1}. The MPEP changes discontinuously with varying impulse $J_p$. (a) The black curve shows the MPEP for $F=0$. In the presence of a delta-shape pulse with impulse $J_p=J_p^{\rm crit}-0$, with $J_p^{\rm crit}\approx 0.79$, the MPEP jumps between the red dots, whereas for  $J_p=J_p^{\rm crit}+0$, it jumps between the blue dots. (b) The action $R(J_p)$ vs $J_p$. The action has a kink at $J_p=J_p^{\rm crit}$. The inset shows the derivative $dR/dJ_p$ with a jump at $J_p^\mathrm{crit}$.}
    \label{fig:deltaPhaseChange}
\end{figure}

The function $R(J_p)$ becomes more complicated if $U'(q)$ has more than one local maximum. This case is illustrated in Fig.~\ref{fig:deltaPhaseChange}(a). Here, quite generally, in a certain range of $J_p$
there are two solutions of the equation $U'(q_f) = U'(q_i)$ for the same value of $J_p$. The possible $q_i$ and $q_f$ for each of the solutions are shown in Fig.~\ref{fig:deltaPhaseChange}(a) by the red and blue dots.
\begin{figure}
    \centering
    \includegraphics[width=\linewidth]{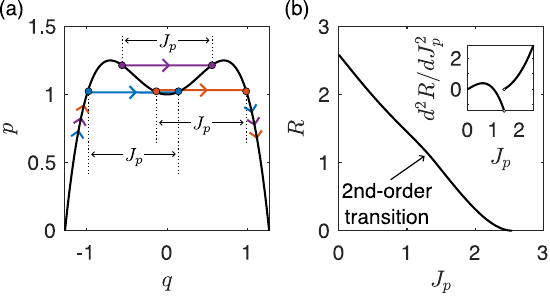}
    \caption{Escape assisted by a delta pulse in the symmetric potential given by  Eq.~\eqref{eq:deltaPulse_U2}. (a) The  MPEP for $F=0$, $p^{(0)}=U'(q^{(0)})$, is plotted in black. The three extremal trajectories given by Eq.~\eqref{eq:Qpm_deltaF} for the same impulse $J_p=1.35$ are shown by the orange, blue, and purple lines. The arrows and the dots that show  the initial and final positions of the jumps have the same color coding. The blue and orange trajectories show spontaneous symmetry breaking for $J_p<J_p^\mathrm{bif}$, where $J_p^\mathrm{bif}$ is the bifurcational value of $J_p$. These trajectories  are related by reflection about the line $q=0$, and provide the degenerate MPEPs for the chosen parameters. Their action is smaller than for the purple trajectory. (b) The action corresponding to the MPEP as a function of $J_p$. Its second derivative, shown in the inset, jumps discontinuously at $J_p^\mathrm{bif}$. The considered model sets  $J_p^\mathrm{bif} = \sqrt{2}$.}
    \label{fig:delta2ndOrderPhaseChange}
\end{figure}

As a consequence, the function $R(J_p)$, as given by \cref{eq:R_delta}, has two branches which correspond to ``jumping'' between the blue dots or the red dots. The physically meaningful branch is the one that gives the absolute minimum to $R$.
As $J_p$ varies, the MPEP can therefore switch from one branch to another when the values of $R$ coincide.
At this transition, the synchronization of the MPEP with the pulse changes discontinuously, i.e., $q_{i,f}$ vary discontinuously. While the action $R(J_p)$ is continuous at the transition, its derivative
\begin{align}
    \frac{d R}{d J_p} = -U'(q_i) =-U'(q_f)\label{eq:dRdJp}
\end{align}
is discontinuous. This effect is similar, to some extent, to a transition  between different escape paths in systems driven by bimodal periodic drive \cite{Dykman1997a,Luchinsky1999b}. We note, however, the qualitative difference from the analysis in Ref.~\cite{Dykman1997a,Luchinsky1999b}, since here we consider a single pulse and the transition occurs just with the varying of the pulse area. The transition is reminiscent of a first-order phase transition, where $q_i$ is the order parameter and $R$ is the free energy.

This phenomenon occurs in a broad range of potentials $U(q)$ with a combination of at least two steep and shallow sections, so that  $U'(q)$ displays multiple peaks. Figure~\ref{fig:deltaPhaseChange}(a) shows an example of $U'(q)$ where we consider the potential
\begin{align}
    \label{eq:deltaPulse_U1}
    U(q) = q - \frac{q^3}{3} - 0.45\left(\frac{\cos (2\pi q)}{2\pi} + \frac{\cos(3\pi q)}{3\pi}\right) ,
\end{align}
and the system escapes from $q_a=-1$ over the top of the barrier at \mbox{$q_b=1$}. Near the transition, the MPEPs for \mbox{$J_p=J_p^{\rm crit} - 0$} and \mbox{$J_p=J_p^{\rm crit}+0$} follow the black curve except during the pulse when they jump between the red and blue dots, respectively, as indicated by the corresponding arrows. The effective phase transition occurs at \mbox{$J_p^{\rm crit}\approx 0.79$}. Figure~\ref{fig:deltaPhaseChange}(b) depicts the action for the MPEP, which exhibits the expected discontinuity in its derivative at the transition (see inset).


\subsubsection{Singularities of the activation energy for symmetric barriers}\label{subsec:U'_symmetric}

A different transition may occur when, besides having several extrema, $U'(q)$ exhibits a reflection symmetry about the midpoint of $q_a$ and $q_b$, which we take to be at $q=0$. 
This  symmetry gives a solution to Eq.~\eqref{eq:Qpm_deltaF} with $q_i=-q_f$, and also implies that symmetry-breaking solutions appear in pairs, i.e., if $(q_i,q_f)$ form a solution, then $(-q_f, -q_i)$ also form a solution, with the corresponding instanton trajectories having the same action. 

A transition between the trajectories with $q_f = -q_i$ and $q_f\neq -q_i$ occurs where $U'(q_f)$ has an extremum, i.e., at the bifurcational (critical) impulse $J_p^\mathrm{bif}=2q^*$, where $q_f = - q_i$ and
\begin{align}
    U''(q^*)=U''(-q^*)=0 , \qquad q^* = q_f >0 .
    \label{eq:q>crit}
\end{align}
At $J_p = J_p^\mathrm{bif}$, the solution to the equation of motion~\eqref{eq:var_eom_q} bifurcates, with a pair of symmetry-breaking solutions created or destroyed depending on the shape of the potential near $q^*$, as we show below.

For an impulse close to the bifurcational value, $J_p = J_p^\mathrm{bif} + \delta J_p$, we write $q_f = q^* + \delta q+\delta J_p/2$, where $\delta J_p$ and $\delta q$ are small. Expanding $U'(q)$ near the bifurcation point $q=q^*$ gives 

\[
U'(q) = v_0 + \frac{1}{2}v_2\left(\delta q+\frac{1}{2}\delta J_p\right)^2 + \frac{1}{6}v_3\left(\delta q + \frac{1}{2}\delta J_p\right)^3 + \dots ,
\]
where $v_n=U^{(n+1)}(q^*)$. This expansion determines $U'(q)$ near $q=-q^*$ via the reflection symmetry $U'(-q)=U'(q)$. We also have $q_i =q_f-J_p= -q^* +\delta q -\delta J_p/2$. Substituting the expansions of $U'(q)$ and $ U'(-q)$ into Eq.~\eqref{eq:Qpm_deltaF} we obtain, to the leading-order in $\delta J_p$,
\begin{align}
    v_2 \,\delta J_p \,\eta + \frac{v_3}{3} \eta^3 = 0, \quad \eta = \delta q.
    \label{eq:pitchfork}
\end{align}
This equation is reminiscent of the condition that defines stable states at a pitchfork bifurcation, or the equation for the order parameter obtained by  minimizing the free energy of the $\phi^4$ theory. In the present case, the analog of the free energy is a Landau-type expansion of the action, which is considered as a function of $J_p$ and $\eta$. Near the bifurcational value of $J_p$, and with the account taken of the symmetry of $U'(q)$, it has the form, as seen from \cref{eq:R_delta},
\begin{align}
    \label{eq:R_free_energy}
    R(J_p,\eta) = R_\mathrm{sym}(J_p) - \frac{1}{2} v_2 \,\delta J_p \,\eta^2 - \frac{v_3}{12} \eta^4.
\end{align}
Here, $R_\mathrm{sym}(J_p)$ is the value of $R$ for the symmetric trajectory, namely $\delta q=0$.

The three solutions of \cref{eq:pitchfork} provide the extrema of $R(J_p,\eta)$. They read 
\begin{align}
    \eta = 0, \qquad \eta = \pm \sqrt{-\frac{3 v_2\delta J_p}{v_3}}.
    \label{eq:delta_q_sols}
\end{align}
The first solution, $\eta=0$, preserves the symmetry of the MPEP in phase space, $p(-q)=p(q)$, while the second and third solutions are a pair of symmetry-breaking solutions. If $v_2/v_3<0$, they exist for $\delta J_p>0$, while if $v_2/v_3>0$, they exist for $\delta J_p<0$. The difference in the action between the symmetry-preserving and symmetry-breaking solutions is obtained by substituting Eq.~\eqref{eq:delta_q_sols} into Eq.~\eqref{eq:R_free_energy}, which gives, to the leading order in $\delta J_p$,
\begin{align}
    R_{\rm sym} - R_{\rm breaking} = -\frac{3v_2^2 (\delta J_p)^2}{4 v_3} .
    \label{eq:R_preserve_breaking}
\end{align}
Since the MPEP corresponds to the trajectory with the smallest action, for $v_3<0$ it is given by the symmetry-breaking solutions when they exist. Thus, the MPEP switches between the symmetry-preserving and symmetry-breaking solutions at the bifurcational impulse $J_p^\mathrm{bif} = 2q^*$. In this case, Eq.~\eqref{eq:R_preserve_breaking} shows that both the action and its derivative are continuous at $J_p^\mathrm{bif}$, but that the second derivative $d^2 R/dJ_p^2$ jumps discontinuously by $3v_2^2/2v_3$.  When $v_3>0$, none of the three local solutions gives the MPEP, as the local expansion of Eq.~\eqref{eq:R_free_energy} is unbounded below in $\eta$ and thus cannot capture the global minimum of $R$. This case will be considered in a follow-up paper.

There is similarity between the switching between the MPEPs in this time-dependent one-variable problem with symmetry and the switching between the MPEPs in a symmetric time-independent two-variable system \cite{Maier1993,Maier1996}. In both cases, the transition between the MPEPs is analogous to a second-order phase transition, as seen from~\cref{eq:R_free_energy}.

Reflection symmetry does not preclude first-order-like transitions at other values of $J_p$. If the symmetry of $U'(q)$ is weakly broken, the action acquires a linear term
\begin{equation}
    R(J_p,\eta) = R_\mathrm{sym}(J_p) - \frac{1}{2} v_2 \,\delta J_p \,\eta^2 - \frac{v_3}{12} \eta^4 - A\eta ,
\end{equation}
which is analogous to a weak bias field near a second-order phase transition.
This function can have an absolute minimum and a ``metastable'' minimum. Since we consider a dynamical process, however, there is no hysteresis and the MPEP corresponds to the global minimum of $R$ for a given $A$. 

As an example of an effective second-order transition, we consider the potential
\begin{align}
    \label{eq:deltaPulse_U2}
    U(q) = q+\frac{q^3}{3}-\frac{q^5}{5} .
\end{align}
The system escapes from $q_a=-\sqrt{1/2+\sqrt{5}/2}$ over the barrier top at $q_b=\sqrt{1/2+\sqrt{5}/2}$. Using Eq.~\eqref{eq:q>crit} we identify the bifurcational impulse $J_p^\mathrm{bif}=\sqrt{2}$. For $J_p<\sqrt{2}$, Eq.~\eqref{eq:Qpm_deltaF} has three solutions that correspond to the three trajectories shown in Fig.~\ref{fig:delta2ndOrderPhaseChange}(a) for $J_p=1.35$. The MPEPs are  the two degenerate symmetry-breaking trajectories which jump between the blue circles or between the orange circles. The third extremal trajectory (with a larger action), which respects the symmetry of $U'(q)$, corresponds to the jump between the purple circles. At $J_p=\sqrt{2}$, the two symmetry-breaking trajectories and the symmetric trajectory merge, and only the symmetric trajectory persists for $J_p>\sqrt{2}$. Figure~\ref{fig:delta2ndOrderPhaseChange}(b) shows the action corresponding to the MPEP, whose second derivative, $d^2 R/dJ_p^2$, is discontinuous at the transition.


\section{A square pulse}
\label{sec:extended_pulses}

We now turn to the effects of a finite duration of the pulses, where the pulse width is comparable to the relaxation time $t_r$. As a simple model, consider a square  force pulse of height $F_0$ and duration $\Delta t$:
\begin{align}
    \label{eq:boxF_F_defn}
    F(t) = \left\{
    \begin{array}{ll}
        F_0,    & |t|<\frac{\Delta t}{2} , \\[0.25em]
        0,      & |t|\geq \frac{\Delta t}{2} .
    \end{array}
    \right.
\end{align}
It is easy to see that, for  $|t|>\Delta t/2$, the MPEP has the form $\dot q = U'(q)$. During the pulse, the equation of motion \eqref{eq:var_eom_q} can be integrated to give 
\begin{align}
\label{eq:eom_q_boxF}
    \dot{q}^2 & = \left[U'(q)-F_0\right]^2 + 4E_0 ,  & \text{for} \; |t|<\Delta t/2 , 
\end{align}
where $E_0$ is an integration constant that can be associated with the  instanton energy defined by the Hamiltonian Eq.~\eqref{eq:calH}. 

Since $F(t)$ has a step at $t=\pm\Delta t/2$, Eq.~\eqref{eq:var_eom_q} shows that $\dot q$ does as well. The step size of $\dot q$ is $ -F_0\,\sgn (t)$. This means that $\dot q(-\Delta t/2 +0) = U'(q_-) + F_0$ and $\dot q(\Delta t/2 -0) = U'(q_+) + F_0$, where $q_\pm$ are the values of $q(t)$ for $t=\pm \Delta t/2$. We have used that $\dot q = U'(q)$ for $|t|>\Delta t/2$ and that $q(t)$ is continuous. Therefore, from \cref{eq:eom_q_boxF}, for \mbox{$t=\pm\Delta t/2$} ($|t|=(\Delta t/2) - 0$),
\begin{align}
    U'(q_\mp) F_0 = E_0
\end{align}
and 
\begin{align}
    \label{eq:boxF_Up_Qpm}
    U'(q_-)=U'(q_+) .
\end{align}
Similar to the solution for short pulses, the MPEP synchronizes with the applied force pulse such that the force acts between points of equal slope $U'(q)$ of the potential. When $U'(q)$ has one maximum, this corresponds to the steepest portion of the potential barrier. The constants $q_\pm$ are determined by  solving Eqs.~\eqref{eq:boxF_Up_Qpm} and \eqref{eq:eom_q_boxF},  which is generally done numerically. This analysis parallels that of~\citep{Israeli2020,Assaf2021}, where population switching was studied for temporary changes in the population environment.

In the limit of a short square pulse, $\Delta t\to 0$, the solution to Eq.~\eqref{eq:eom_q_boxF} coincides with the results in Sec.~\ref{subsec:short_dt}. In the opposite limit of a wide pulse with  fixed amplitude, $\Delta t \to \infty$, we obtain $U'(q_\pm)\to 0$ and the MPEP becomes the time-reversed Newtonian path in the tilted potential $U(q) - F_0 q$. Note that the positions of the stationary states, i.e., the local minimum  and maximum of the potential, shift accordingly.
\begin{figure}
    \centering
    \includegraphics[width=\linewidth]{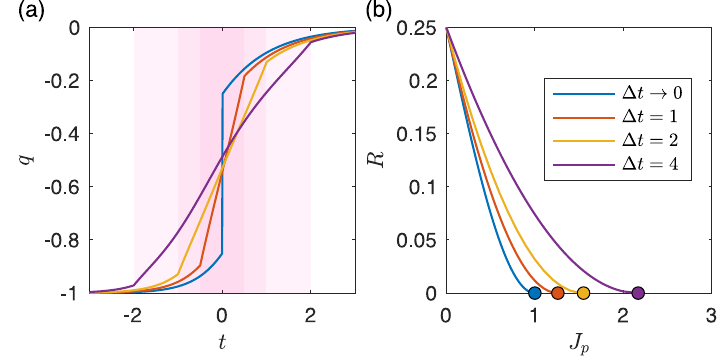}
    \caption{MPEP for a particle in a Duffing potential subject to a rectangular force pulse of width $\Delta t$ and amplitude $F_0$, so that the impulse is $J_p = F_0\Delta t$. (a) The MPEPs for $J_p=0.6$ and increasing $\Delta t$ are shown as  functions of time. The pink shaded regions indicate times when the force pulses are on. (b) The action $R$ associated with the MPEP as a function of the force impulse $J_p$ for $\Delta t=1,2,4$, where the zero-duration limit (blue) is given by Eq.~\eqref{eq:delta_R_Duffing}. The filled circles indicate the critical values of $J_p$ for which the action vanishes.}
    \label{fig:rectangular_pulse}
\end{figure}

In Fig.~\ref{fig:rectangular_pulse}(a) we illustrate the change of the MPEP with a varying width $\Delta t$ of a square pulse for the Duffing potential as in Eq.~\eqref{eq:U_Duffing}, and with the pulse area set to $J_p\equiv F_0\,\Delta t=0.6$. Figure~\ref{fig:rectangular_pulse}(b) shows that the action $R$ falls off as the pulses shorten. This can be understood by noting that, from \cref{eq:var_eom_q},
\[\frac{d R}{d\, \Delta t} = \frac{J_p}{2(\Delta t)^2}\int_{|t|\leq \Delta t/2} dt\, \left[\dot q + U'(q) - \frac{J_p}{\Delta t}\right].
\]
The expression in the square brackets is positive: it varies from $2U'(q_-)>0$ for $t=-\Delta t/2$ to $2U'(q_+)>0$ for $t=\Delta t/2$, and does not change sign, as seen from \cref{eq:eom_q_boxF}. It follows that $dR/d(\Delta t) >0$.

While square force pulses are analytically tractable, a more realistic analysis requires considering force pulses that turn on and off smoothly and vary over the  duration of the pulse. For comparatively narrow tails, where the force amplitude rises from $0$ over a short timescale 
$\delta t \ll t_r$, the tails smoothen out the instanton solution, which becomes differentiable at times when the pulse is turned on and off. The linear in $\delta t/t_r$ correction to the action $R$ depends on the integrals of $F(t)$ over the time when the drive is turned on and off and is independent of the form of $F(t)$ (see Appendix~\ref{subsec:tails_MD}).

The analysis of the effect on $R$ of force pulses with arbitrary shapes requires solving the equation for the MPEP, Eq.~\eqref{eq:var_eom_q}, numerically. This is relevant for biological applications in particular, where pulses can be smooth. An example of interest is a Gaussian pulse, $F(t) = F_0\exp (-t^2/2\sigma^2)$. Like square pulses, these reduce to a $\delta$-like pulse for $\sigma\ll t_r$, and give rise to adiabatic escape for $\sigma\gg t_r$ with an effective tilted potential $U(q)-F_0q$. The effect, described in Appendix~\ref{sec:gaussian}, is qualitatively similar to square pulses but with a smooth MPEP, thereby bridging the limiting cases discussed. 

\section{The effect of inertia}
\label{sec:intertial}

The approximation of overdamped Brownian motion applies to a broad range of systems, as indicated in Sec.~\ref{sec:intro}. It is important, however, to understand the role of inertial effects, even when the inertia is weak. These effects significantly enrich the dynamics of escape by doubling the number of dynamical variables. In turn, this strongly complicates the analysis of escape.

Here we consider the effect of weak inertia. Besides being of interest on its own, this is particularly important for systems close, but not too close, to  bifurcation points. As mentioned in the Introduction, in the immediate vicinity of bifurcation points that involve merging of stable and unstable states, the dynamics is overdamped and is described by a single variable, a ``soft mode.'' As the system moves away from a bifurcation point, it is necessary to take into account other dynamical variables that often come into play due to inertia. This is the case for various mesoscopic  vibrational systems, in particular, cf. ~\cite{Defoort2015}.

We will consider the effect of inertia on the activation energy in the simple case of escape from a potential well for a pulse-driven Brownian particle. The effect can be described by incorporating the inertial term into the Lagrangian in the variational problem Eq.~(\ref{eq:MD_Lagrangian}), i.e., replacing $L(\dot q,q;t) \to L(\ddot q,\dot q,q;t)$ with 
\begin{align}
    \label{eq:inertial_Lagrangian}
    L(\ddot q,\dot q,q;t) =\frac{1}{4}[m\ddot q + \dot q + U'(q) - F(t)]^2, 
\end{align}
where $m$ is the scaled effective mass of the  particle. The MPEP in this case is described by a fourth-order differential equation \cite{Machlup1953}. Weak inertia means that $m$ is small such that $m /t_r \ll 1$. Generally, since $m$ multiplies $d^4q/dt^4$ in the variational equation, it may lead  to singularities, but Ref.~\cite{Hottovy2015} and the papers cited therein show the convergence in probability at the zero-mass limit (though referring specifically to the case of no time-dependent forces).

Inertia does not change the activation energy in the absence of a force. The unperturbed escape trajectory for  the Lagrangian \eqref{eq:inertial_Lagrangian} with $F(t)=0$ is 
described by the equation
\[m\ddot q\0 - \dot q\0 + U'(q\0)=0, \quad R\0 = U(q_b) - U(q_a).
\]
In the presence of a time-dependent force, inertial effects lead to corrections to $R$. For a smooth function $F(t)$ these corrections can be found using standard perturbation theory. To the first order in $m$, after taking into account \cref{eq:var_eom_q} and the boundary conditions $\dot q(t)\to 0$ for $t\to \pm\infty$, we obtain
\begin{align}
    \label{eq:inertial_correction}
\delta R = -\frac{m}{2}\int dt\,\frac{dU'}{dt}[\dot q - F(t)],
\end{align}
where $q\equiv q(t)$ is evaluated along the  optimal escape trajectory given by Eq.~(\ref{eq:var_eom_q}).

Interestingly, for a square force pulse, the leading-order inertial correction to the action vanishes. This can be seen  by noting that, before and after the pulse, where $F=0$, we have $\dot q = U'(q)$ and, since $U'(q)$ is the same at the beginning and the end of the pulse, the contribution of these times to the integral \eqref{eq:inertial_correction} vanishes. In the range where $F(t)\neq 0$ we find, from Eqs.~\eqref{eq:eom_q_boxF} and \eqref{eq:boxF_Up_Qpm}, that $\dot q - F(t)$ is a function of $U'(q)$. The integrand during the pulse is thus a total derivative of a function of $U'(q)$, and since $U'(q)$ is the same at the beginning and end of the pulse, the contribution to the integral from the leading-order in $m$ term is again zero. 

\begin{figure}
    \centering
    \includegraphics[width=0.6\linewidth]{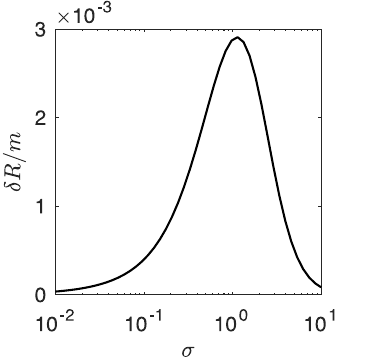}
    \caption{First-order inertial correction $\delta R/m$ to the activation energy for escape in a Duffing potential, assisted by a Gaussian pulse of fixed impulse $J_p=0.6$, as a function of the pulse width $\sigma$.}
    \label{fig:weakinertiaGaussian}
\end{figure}

The square bracket in Eq.~\eqref{eq:inertial_correction} can be replaced with $2p$ by noting that $\int dt \, U' dU'/dt=0$, and thus the inertial correction can be understood geometrically as the (signed) area under the trajectory in phase space $(U', p)$. The vanishing of the correction in Eq.~\eqref{eq:inertial_correction} thus extends to short pulses of arbitrary shape in the limit where their width vanishes. For an arbitrary pulse shape, however, the inertial correction typically does not vanish, as is shown in Fig.~\ref{fig:weakinertiaGaussian} for a Gaussian force pulse.

\section{Discussion}\label{sec:conclusions}

We have calculated the probability of thermal escape assisted by a single force pulse and the associated MPEP in the limit of weak noise. We considered force pulses of arbitrary amplitude, which can lower or even temporarily destroy the potential barrier between the stable and unstable states. The MPEP and its associated action were obtained for weak pulses, short pulses, and square and Gaussian force pulses. The MPEP is found to synchronize with the applied force, which demonstrates that escape occurs due to cooperation between the applied force and thermal fluctuations in the system.

Singular features in the activation energy were identified. In particular, when the gradient of the potential barrier, $U'(q)$, has multiple local maxima, the MPEP can change discontinuously as the applied force pulse varies smoothly. This phenomenon is analogous to a first-order phase transition. When $U'(q)$ further exhibits a reflection symmetry, a second-order-like phase transition may occur. These analogs of phase transitions were shown to arise for finite pulse impulses. They  illustrate strong deviations in both the MPEP and its associated action from weak-force predictions.

Pulse-assisted thermal switching might offer a complementary dynamical perspective on allostery, the functional coupling between distant sites in a macromolecule. Established thermodynamic descriptions (e.g., the Monod-Wyman-Changeux (MWC)~\cite{Monod:1965}, Koshland-N\'{e}methy-Filmer (KNF)~\cite{Koshland:1966}, and elastic-network approaches linking allostery to mechanical criticality~\cite{Vossel:2025,Flechsig:2017,Rocks:2017,Rocks:2024,Pisanty:2025}) largely address equilibrium populations of conformational states or static responses rather than the dynamics of switching itself. However, these dynamics relate closely to the mechanism considered here because they are affected 
by thermal fluctuations. Cooperation of these fluctuations with transient, directed perturbations can
make otherwise rare, fluctuation-driven transitions far more likely. 

A well-understood example occurs in rhodopsin, where photoisomerization of the molecule retinal delivers a sub-picosecond mechanical impulse to the protein scaffold and initiates an allosteric signaling cascade~\cite{Schoenlein_rhodop,Palczewski_rhodopcrystal}. 
Perturbative pulse sources can also take the form of small molecule binding, post-translational modifications, or mechanical stresses from the cytoskeleton. Impulsive events of these kinds, if they are much shorter than the conformational relaxation time, fall in the short-pulse regime of Sec.~\ref{sec:sharp_pulses}.

The correspondence between biological perturbations and pulse-regimes of thermal state switching indicates that, combined with appropriate experimental design, the variational approach developed here could be useful in predicting how the amplitude, duration, and shape of a biological ``kick'' tunes switching probabilities.  
In experimental studies, for example, pulses can be delivered artificially, as has been shown through optogenetic control of chemotaxis where light pulses of tunable intensity drive state switching of the bacterial flagellar motor~\cite{Vrabioiu2026}. 

In terms of applications, we believe that the strong, and to some extent counterintuitive, dependence of the switching probability on the shape and intensity of pulses that drive a fluctuating system, may be used for selectively detecting pulses. This adds to the importance of understanding pulse-induced switching in various physical, chemical, and biological systems.

\begin{acknowledgments}
This research was supported in part by the Gordon
and Betty Moore Foundation (Award No. GBMF12214). R.J.R. also acknowledges support from the National Science Foundation through the Physics Frontier Center for Living Systems (PHY-2317138).
\end{acknowledgments}

\appendix

\section{Short tails of square pulses}
\label{subsec:tails_MD}

Here we describe the effects of tails of square force pulses  on the MPEP and the activation energy. 

For a rapid increase in the force amplitude from zero at $t_{i,\mathrm{on}}$ to $F_0$ at $t_{f,\mathrm{on}}= t_{i,\mathrm{on}} + \delta t$, Eq.~(\ref{eq:var_eom_q}) can be linearized about the ``turn-on'' point $q_\mathrm{on}$, which is reached at time $t_{i,\mathrm{on}}$ and given by $\dot q(t_{i,\mathrm{on}}) = U'(q_\mathrm{on})$. For $t\leq t_{f,\mathrm{on}}$, this gives 
\begin{align}
    \label{eq:q_dot_sharp}
&\delta q_\mathrm{on}(t)= \lambda_\mathrm{on}^{-1}\int_{t_{i,\mathrm{on}}}^t dt' 
\sinh[\lambda_\mathrm{on}(t-t')]r_\mathrm{on}(t')
,\nonumber\\
&\lambda_\mathrm{on} = \left(\frac{1}{2} d^2U^{\prime\;2}/dq^2\right)^{1/2}, \quad r_\mathrm{on}=\dot F - U''(q_\mathrm{on})F,
\end{align}
where $\delta q_\mathrm{on} = q-q_\mathrm{on}$ and $\lambda_\mathrm{on}$ is calculated for $q=q_\mathrm{on}$. 

We assume that the transient time $\delta t$ during which  $F(t)$ changes is small compared to $|\lambda_\mathrm{on}|^{-1}, |U''(q_\mathrm{on})|^{-1}$. The overall change of $q$ and $\dot q$ over the time $\delta t$ during which $F(t)$ sharply increases is then
\begin{align}
    \label{eq:q_increment_tail}
    &\Delta q_\mathrm{on}= q(t_{f,\mathrm{on}}) - q(t_{i,\mathrm{on}}) \approx \int_{t_{i,\mathrm{on}}}^{t_{f,\mathrm{on}}}dt F(t), \nonumber\\
    &\Delta \dot q_\mathrm{on} =\dot q(t_{f,\mathrm{on}}) - \dot q(t_{i,\mathrm{on}})\approx F(t_{f,\mathrm{on}}) - U''(q_\mathrm{on})\Delta  q_\mathrm{on},
\end{align}
where we set $F(t_{i,\mathrm {on}})=0$.

Interestingly, to the leading order in $|U''(q_\mathrm{on})|\delta t$, the expression $\dot q + U'(q)-F(t)$ is unchanged by the presence of the tails. This means that there is no direct contribution to the activation energy $R$ over time $\delta t$. 
However, once $F(t)$ has reached its stationary value $F_0$, the value of the energy $E_0$ of the instanton gains a correction,
\[ E_0 = F_0 U'(q_\mathrm{on}) -  U'(q_\mathrm{on}) U''(q_\mathrm{on})\Delta  q_\mathrm{on}.\]

To describe the dynamics when the field starts turning off at time $t_{i,\mathrm{off}} =t_{f,\mathrm{on}} + \Delta t$, one can use the same solution for $\delta q, \delta \dot q$, except that $q$ and $\dot q$ must be evaluated at $t=t_{f,\mathrm{off}}$ when $F(t)=0$, i.e., from $q_\mathrm{off} = q(t_{f,\mathrm{off}})$ and $\dot q_\mathrm{off} = U'\bigl(q(t_\mathrm{off})\bigr)$. This gives 
\begin{align}
    \label{eq:q_decrement_tail}
    &\Delta  q_\mathrm{off}= q(t_{i,\mathrm{off}}) - q(t_{f,\mathrm{off}}) \approx \int_{t_{f,\mathrm{off}}}^{t_{i,\mathrm{off}}}dt F(t), \nonumber\\
    &\Delta \dot q_\mathrm{off} =\dot q(t_{i,\mathrm{off}}) - \dot q(t_{f,\mathrm{off}}) \nonumber\\
    &\approx F(t_{i,\mathrm{off}})  - U''(q_\mathrm{off})\Delta q_\mathrm{off},
\end{align}
where we set $F(t_{f,\mathrm{off}}) = 0$.

The synchronization condition for a square pulse now reads
\[U'(q_\mathrm{on})[F_0-U''(q_\mathrm{on})\Delta  q_\mathrm{on}] =U'(q_\mathrm{off})[F_0-U''(q_\mathrm{off})\Delta q_\mathrm{off}].  \]

The effect of the short tails on the action can be obtained by noting that Eqs.~\eqref{eq:q_increment_tail} and \eqref{eq:q_decrement_tail} can be mimicked by  the effective force pulses
\begin{align}
    \label{eq:Feff_short_tails}
    F_{\rm eff}(t) = F(t) + J_1 \delta(t+\Delta t/2) + J_2 \delta (t-\Delta t/2), 
\end{align}
with $J_1=\int_{t_{i,\rm{on}}}^{t_{f,\rm{on}}} dt \, F(t)$ and $J_2=\int_{t_{i,\rm{off}}}^{t_{f,\rm{off}}} dt \, F(t)$ denoting the (small) impulses of the tails before and after the body of the force pulse, respectively. Using a perturbation expansion to first order for $J_1,J_2\propto \delta t$, substituting Eq.~\eqref{eq:Feff_short_tails} into Eq.~\eqref{eq:calR}, and expanding for $\delta t \ll t_r$ gives the change in the action due to the tails as
\begin{align}
    \label{eq:R_short_tails}
    \delta R \approx -\left[J_1 U'\left(q_{\rm on}\right) + J_2 U'\left(q _{\rm off}\right)\right] ,
\end{align}
with $q_\mathrm{on} = q_-$ and $q_\mathrm{off} = q_+$, where $q_\pm$ are the values of $q$ given by \cref{eq:boxF_Up_Qpm}.


\section{Gaussian pulses}
\label{sec:gaussian}

\begin{figure*}[t]
  \centering
  \begin{minipage}[t]{0.46\textwidth}
    \centering
    \includegraphics[width=\linewidth]{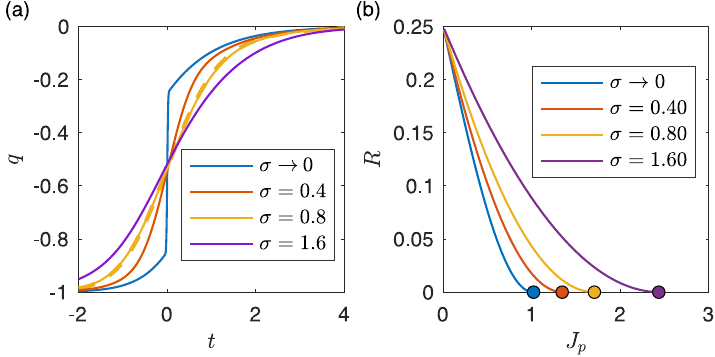}
    \caption{(a) MPEP for a particle in a Duffing potential subject to a Gaussian force pulse with impulse $J_p=0.6$ ($J_p=(2\pi)^{1/2}\sigma F_0$) and various widths $\sigma$. The dashed orange line denotes the perturbative solution discussed in Sec.~\ref{sec:weakFinst} for $\sigma=0.8$. (b) The action $R$ of the MPEP as a function of $J_p$ for various $\sigma$. The filled circles indicate the critical values of $J_p$ for which the action vanishes.}
    \label{fig:gaussian_pulse}
  \end{minipage}\hfill
  \begin{minipage}[t]{0.46\textwidth}
    \centering
    \includegraphics[width=\linewidth]{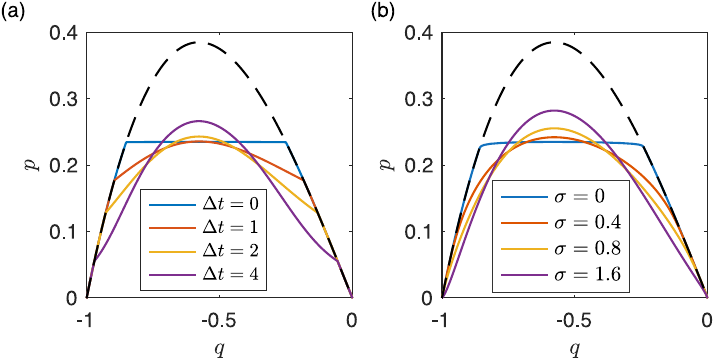}
    \caption{The MPEP for a (a) square pulse and (b) Gaussian pulse, with various widths as indicated and with area $J_p=0.6$. The black dashed line indicates the unforced MPEP (i.e., $p=U'(q)$).}
    \label{fig:square_gaussian}
  \end{minipage}
\end{figure*}

Here we show numerical solutions to the MPEP of Eq.~\eqref{eq:var_eom_q} for a Gaussian force pulse
\begin{equation}
    F(t) = F_0e^{-t^2/2\sigma^2},
\end{equation}
where $F_0$ and $\sigma$ are the amplitude and width of the pulse, and for a system described by the Duffing potential (see Eq.~\eqref{eq:U_Duffing}). The MPEP is shown in Fig.~\ref{fig:gaussian_pulse}(a) for $J_p=0.6$ and $\sigma=0,0.4,0.8$ and $1.6$. It exhibits qualitative similarities with the solution to the MPEP for a rectangular pulse from Fig.~\ref{fig:rectangular_pulse}(a), with the notable difference that the instanton is now smooth. The orange dashed curve in Fig.~\ref{fig:gaussian_pulse}(a) shows the weak-force predictions for the instanton (see Eqs.~\eqref{eq:weakperturb} and~\eqref{eq:q1} of Sec.~\ref{sec:weakFinst}) for $\sigma=0.8$, including its leading-order deformation due to the force pulse, $q^{(1)}$. This is consistent with the numerical solution to Eq.~\eqref{eq:var_eom_q}.

The MPEPs for square and Gaussian pulses are shown in Fig.~\ref{fig:square_gaussian} in phase space. The smoothness of the Gaussian pulse dictates a smooth trajectory in phase space, in contrast to the square pulse where kinks in the trajectory occur when the pulse is turned on and off. Nonetheless, we observe qualitative similarity between the solutions to the MPEP.

\begin{thebibliography}{63}%
\makeatletter
\providecommand \@ifxundefined [1]{%
 \@ifx{#1\undefined}
}%
\providecommand \@ifnum [1]{%
 \ifnum #1\expandafter \@firstoftwo
 \else \expandafter \@secondoftwo
 \fi
}%
\providecommand \@ifx [1]{%
 \ifx #1\expandafter \@firstoftwo
 \else \expandafter \@secondoftwo
 \fi
}%
\providecommand \natexlab [1]{#1}%
\providecommand \enquote  [1]{``#1''}%
\providecommand \bibnamefont  [1]{#1}%
\providecommand \bibfnamefont [1]{#1}%
\providecommand \citenamefont [1]{#1}%
\providecommand \href@noop [0]{\@secondoftwo}%
\providecommand \href [0]{\begingroup \@sanitize@url \@href}%
\providecommand \@href[1]{\@@startlink{#1}\@@href}%
\providecommand \@@href[1]{\endgroup#1\@@endlink}%
\providecommand \@sanitize@url [0]{\catcode `\\12\catcode `\$12\catcode
  `\&12\catcode `\#12\catcode `\^12\catcode `\_12\catcode `\%12\relax}%
\providecommand \@@startlink[1]{}%
\providecommand \@@endlink[0]{}%
\providecommand \url  [0]{\begingroup\@sanitize@url \@url }%
\providecommand \@url [1]{\endgroup\@href {#1}{\urlprefix }}%
\providecommand \urlprefix  [0]{URL }%
\providecommand \Eprint [0]{\href }%
\providecommand \doibase [0]{https://doi.org/}%
\providecommand \selectlanguage [0]{\@gobble}%
\providecommand \bibinfo  [0]{\@secondoftwo}%
\providecommand \bibfield  [0]{\@secondoftwo}%
\providecommand \translation [1]{[#1]}%
\providecommand \BibitemOpen [0]{}%
\providecommand \bibitemStop [0]{}%
\providecommand \bibitemNoStop [0]{.\EOS\space}%
\providecommand \EOS [0]{\spacefactor3000\relax}%
\providecommand \BibitemShut  [1]{\csname bibitem#1\endcsname}%
\let\auto@bib@innerbib\@empty
\bibitem [{\citenamefont {Touchette}(2009)}]{Touchette2009}%
  \BibitemOpen
  \bibfield  {author} {\bibinfo {author} {\bibfnamefont {H.}~\bibnamefont
  {Touchette}},\ }\bibfield  {title} {\bibinfo {title} {The large deviation
  approach to statistical mechanics},\ }\href
  {https://doi.org/10.1016/j.physrep.2009.05.002} {\bibfield  {journal}
  {\bibinfo  {journal} {Phys. Rep.}\ }\textbf {\bibinfo {volume} {478}},\
  \bibinfo {pages} {1} (\bibinfo {year} {2009})}\BibitemShut {NoStop}%
\bibitem [{\citenamefont {Vijay}\ \emph {et~al.}(2009)\citenamefont {Vijay},
  \citenamefont {Devoret},\ and\ \citenamefont {Siddiqi}}]{Vijay2009}%
  \BibitemOpen
  \bibfield  {author} {\bibinfo {author} {\bibfnamefont {R.}~\bibnamefont
  {Vijay}}, \bibinfo {author} {\bibfnamefont {M.~H.}\ \bibnamefont {Devoret}},\
  and\ \bibinfo {author} {\bibfnamefont {I.}~\bibnamefont {Siddiqi}},\
  }\bibfield  {title} {\bibinfo {title} {The {Josephson} bifurcation
  amplifier},\ }\href {https://doi.org/10.1063/1.3224703} {\bibfield  {journal}
  {\bibinfo  {journal} {Rev. Sci. Instr.}\ }\textbf {\bibinfo {volume} {80}},\
  \bibinfo {pages} {111101} (\bibinfo {year} {2009})}\BibitemShut {NoStop}%
\bibitem [{\citenamefont {Dykman}(2012)}]{Dykman2012a}%
  \BibitemOpen
  \bibfield  {author} {\bibinfo {author} {\bibfnamefont {M.~I.}\ \bibnamefont
  {Dykman}},\ }\bibfield  {title} {\bibinfo {title} {Periodically modulated
  quantum nonlinear oscillators},\ }in\ \href@noop {} {\emph {\bibinfo
  {booktitle} {Fluctuating {{Nonlinear Oscillators}}: {{From Nanomechanics}} to
  {{Quantum Superconducting Circuits}}}}},\ \bibinfo {editor} {edited by\
  \bibinfo {editor} {\bibfnamefont {M.~I.}\ \bibnamefont {Dykman}}}\ (\bibinfo
  {publisher} {OUP, Oxford},\ \bibinfo {year} {2012})\ pp.\ \bibinfo {pages}
  {165--197}\BibitemShut {NoStop}%
\bibitem [{\citenamefont {Bertini}\ \emph {et~al.}(2015)\citenamefont
  {Bertini}, \citenamefont {De~Sole}, \citenamefont {Gabrielli}, \citenamefont
  {{Jona-Lasinio}},\ and\ \citenamefont {Landim}}]{Bertini2015}%
  \BibitemOpen
  \bibfield  {author} {\bibinfo {author} {\bibfnamefont {L.}~\bibnamefont
  {Bertini}}, \bibinfo {author} {\bibfnamefont {A.}~\bibnamefont {De~Sole}},
  \bibinfo {author} {\bibfnamefont {D.}~\bibnamefont {Gabrielli}}, \bibinfo
  {author} {\bibfnamefont {G.}~\bibnamefont {{Jona-Lasinio}}},\ and\ \bibinfo
  {author} {\bibfnamefont {C.}~\bibnamefont {Landim}},\ }\bibfield  {title}
  {\bibinfo {title} {Macroscopic fluctuation theory},\ }\href
  {https://doi.org/10.1103/RevModPhys.87.593} {\bibfield  {journal} {\bibinfo
  {journal} {Rev. Mod. Phys.}\ }\textbf {\bibinfo {volume} {87}},\ \bibinfo
  {pages} {593} (\bibinfo {year} {2015})}\BibitemShut {NoStop}%
\bibitem [{\citenamefont {Assaf}\ and\ \citenamefont
  {Meerson}(2017)}]{Assaf2017}%
  \BibitemOpen
  \bibfield  {author} {\bibinfo {author} {\bibfnamefont {M.}~\bibnamefont
  {Assaf}}\ and\ \bibinfo {author} {\bibfnamefont {B.}~\bibnamefont
  {Meerson}},\ }\bibfield  {title} {\bibinfo {title} {{{WKB}} theory of large
  deviations in stochastic populations},\ }\href
  {https://doi.org/10.1088/1751-8121/aa669a} {\bibfield  {journal} {\bibinfo
  {journal} {J. Phys. A: Math. Theor.}\ }\textbf {\bibinfo {volume} {50}},\
  \bibinfo {pages} {263001} (\bibinfo {year} {2017})}\BibitemShut {NoStop}%
\bibitem [{\citenamefont {Bressloff}(2021)}]{Bressloff2021}%
  \BibitemOpen
  \bibfield  {author} {\bibinfo {author} {\bibfnamefont {P.~C.}\ \bibnamefont
  {Bressloff}},\ }\href {https://doi.org/10.1007/978-3-030-72515-0} {\emph
  {\bibinfo {title} {Stochastic {{Processes}} in {{Cell Biology}}: {{Volume
  I}}}}},\ \bibinfo {series} {Interdisciplinary {{Applied Mathematics}}},
  Vol.~\bibinfo {volume} {41}\ (\bibinfo  {publisher} {Springer International
  Publishing},\ \bibinfo {address} {Cham},\ \bibinfo {year} {2021})\BibitemShut
  {NoStop}%
\bibitem [{\citenamefont {Kamenev}(2023)}]{Kamenev2023}%
  \BibitemOpen
  \bibfield  {author} {\bibinfo {author} {\bibfnamefont {A.}~\bibnamefont
  {Kamenev}},\ }\href@noop {} {\emph {\bibinfo {title} {Field Theory of
  Non-Equilibrium Systems}}},\ \bibinfo {edition} {2nd}\ ed.\ (\bibinfo
  {publisher} {Cambridge University Press},\ \bibinfo {address} {Cambridge,
  United Kingdom},\ \bibinfo {year} {2023})\BibitemShut {NoStop}%
\bibitem [{\citenamefont {Kramers}(1940)}]{Kramers1940}%
  \BibitemOpen
  \bibfield  {author} {\bibinfo {author} {\bibfnamefont {H.}~\bibnamefont
  {Kramers}},\ }\bibfield  {title} {\bibinfo {title} {Brownian motion in a
  field of force and the diffusion model of chemical reactions},\ }\href
  {https://doi.org/10.1016/S0031-8914(40)90098-2} {\bibfield  {journal}
  {\bibinfo  {journal} {Phys. Utrecht}\ }\textbf {\bibinfo {volume} {7}},\
  \bibinfo {pages} {284} (\bibinfo {year} {1940})}\BibitemShut {NoStop}%
\bibitem [{\citenamefont {Maier}\ and\ \citenamefont
  {Stein}(1993{\natexlab{a}})}]{Maier1993}%
  \BibitemOpen
  \bibfield  {author} {\bibinfo {author} {\bibfnamefont {R.~S.}\ \bibnamefont
  {Maier}}\ and\ \bibinfo {author} {\bibfnamefont {D.~L.}\ \bibnamefont
  {Stein}},\ }\bibfield  {title} {\bibinfo {title} {Effect of focusing and
  caustics on exit phenomena in systems lacking detailed balance},\ }\href
  {https://doi.org/10.1103/PhysRevLett.71.1783} {\bibfield  {journal} {\bibinfo
   {journal} {Phys. Rev. Lett.}\ }\textbf {\bibinfo {volume} {71}},\ \bibinfo
  {pages} {1783} (\bibinfo {year} {1993}{\natexlab{a}})}\BibitemShut {NoStop}%
\bibitem [{\citenamefont {Onsager}\ and\ \citenamefont
  {Machlup}(1953)}]{Onsager1953}%
  \BibitemOpen
  \bibfield  {author} {\bibinfo {author} {\bibfnamefont {L.}~\bibnamefont
  {Onsager}}\ and\ \bibinfo {author} {\bibfnamefont {S.}~\bibnamefont
  {Machlup}},\ }\bibfield  {title} {\bibinfo {title} {Fluctuations and
  irreversible processes},\ }\href {https://doi.org/10.1103/PhysRev.91.1505}
  {\bibfield  {journal} {\bibinfo  {journal} {Phys. Rev.}\ }\textbf {\bibinfo
  {volume} {91}},\ \bibinfo {pages} {1505} (\bibinfo {year}
  {1953})}\BibitemShut {NoStop}%
\bibitem [{\citenamefont {Machlup}\ and\ \citenamefont
  {Onsager}(1953)}]{Machlup1953}%
  \BibitemOpen
  \bibfield  {author} {\bibinfo {author} {\bibfnamefont {S.}~\bibnamefont
  {Machlup}}\ and\ \bibinfo {author} {\bibfnamefont {L.}~\bibnamefont
  {Onsager}},\ }\bibfield  {title} {\bibinfo {title} {Fluctuations and
  irreversible process. {II}. {Systems} with kinetic energy},\ }\href
  {https://doi.org/10.1103/PhysRev.91.1512} {\bibfield  {journal} {\bibinfo
  {journal} {Phys. Rev.}\ }\textbf {\bibinfo {volume} {91}},\ \bibinfo {pages}
  {1512} (\bibinfo {year} {1953})}\BibitemShut {NoStop}%
\bibitem [{\citenamefont {Freidlin}(1988)}]{Freidlin1988}%
  \BibitemOpen
  \bibfield  {author} {\bibinfo {author} {\bibfnamefont {M.~I.}\ \bibnamefont
  {Freidlin}},\ }\bibfield  {title} {\bibinfo {title} {Random perturbations of
  reaction-diffusion equations: {The} quasi-deterministic approximation},\
  }\href@noop {} {\bibfield  {journal} {\bibinfo  {journal} {Trans. Am. Math.
  Soc.}\ }\textbf {\bibinfo {volume} {305}},\ \bibinfo {pages} {665} (\bibinfo
  {year} {1988})}\BibitemShut {NoStop}%
\bibitem [{\citenamefont {Dykman}\ \emph {et~al.}(1992)\citenamefont {Dykman},
  \citenamefont {McClintock}, \citenamefont {Smelyanski}, \citenamefont
  {Stein},\ and\ \citenamefont {Stocks}}]{Dykman1992d}%
  \BibitemOpen
  \bibfield  {author} {\bibinfo {author} {\bibfnamefont {M.~I.}\ \bibnamefont
  {Dykman}}, \bibinfo {author} {\bibfnamefont {P.~V.~E.}\ \bibnamefont
  {McClintock}}, \bibinfo {author} {\bibfnamefont {V.~N.}\ \bibnamefont
  {Smelyanski}}, \bibinfo {author} {\bibfnamefont {N.~D.}\ \bibnamefont
  {Stein}},\ and\ \bibinfo {author} {\bibfnamefont {N.~G.}\ \bibnamefont
  {Stocks}},\ }\bibfield  {title} {\bibinfo {title} {Optimal paths and the
  prehistory problem for large fluctuations in noise-driven systems},\ }\href
  {https://doi.org/10.1103/PhysRevLett.68.2718} {\bibfield  {journal} {\bibinfo
   {journal} {Phys. Rev. Lett.}\ }\textbf {\bibinfo {volume} {68}},\ \bibinfo
  {pages} {2718} (\bibinfo {year} {1992})}\BibitemShut {NoStop}%
\bibitem [{\citenamefont {Array{\'a}s}\ \emph {et~al.}(1998)\citenamefont
  {Array{\'a}s}, \citenamefont {Casado}, \citenamefont {Ordonez}, \citenamefont
  {McClintock}, \citenamefont {Morillo},\ and\ \citenamefont
  {Stein}}]{Arrayas1998}%
  \BibitemOpen
  \bibfield  {author} {\bibinfo {author} {\bibfnamefont {M.}~\bibnamefont
  {Array{\'a}s}}, \bibinfo {author} {\bibfnamefont {J.~M.}\ \bibnamefont
  {Casado}}, \bibinfo {author} {\bibfnamefont {J.~G.}\ \bibnamefont {Ordonez}},
  \bibinfo {author} {\bibfnamefont {P.~V.~E.}\ \bibnamefont {McClintock}},
  \bibinfo {author} {\bibfnamefont {M.}~\bibnamefont {Morillo}},\ and\ \bibinfo
  {author} {\bibfnamefont {N.~D.}\ \bibnamefont {Stein}},\ }\bibfield  {title}
  {\bibinfo {title} {Dispersion of the prehistory distribution: {{Analog}}
  experiments and numerical results},\ }\href
  {https://doi.org/10.1103/PhysRevLett.80.2273} {\bibfield  {journal} {\bibinfo
   {journal} {Phys. Rev. Lett.}\ }\textbf {\bibinfo {volume} {80}},\ \bibinfo
  {pages} {2273} (\bibinfo {year} {1998})}\BibitemShut {NoStop}%
\bibitem [{\citenamefont {Hales}\ \emph {et~al.}(2000)\citenamefont {Hales},
  \citenamefont {Zhukov}, \citenamefont {Roy},\ and\ \citenamefont
  {Dykman}}]{Hales2000}%
  \BibitemOpen
  \bibfield  {author} {\bibinfo {author} {\bibfnamefont {J.}~\bibnamefont
  {Hales}}, \bibinfo {author} {\bibfnamefont {A.}~\bibnamefont {Zhukov}},
  \bibinfo {author} {\bibfnamefont {R.}~\bibnamefont {Roy}},\ and\ \bibinfo
  {author} {\bibfnamefont {M.~I.}\ \bibnamefont {Dykman}},\ }\bibfield  {title}
  {\bibinfo {title} {Dynamics of activated escape and its observation in a
  semiconductor laser},\ }\href {https://doi.org/10.1103/PhysRevLett.85.78}
  {\bibfield  {journal} {\bibinfo  {journal} {Phys. Rev. Lett.}\ }\textbf
  {\bibinfo {volume} {85}},\ \bibinfo {pages} {78} (\bibinfo {year}
  {2000})}\BibitemShut {NoStop}%
\bibitem [{\citenamefont {Chan}\ \emph {et~al.}(2008)\citenamefont {Chan},
  \citenamefont {Dykman},\ and\ \citenamefont {Stambaugh}}]{Chan2008a}%
  \BibitemOpen
  \bibfield  {author} {\bibinfo {author} {\bibfnamefont {H.~B.}\ \bibnamefont
  {Chan}}, \bibinfo {author} {\bibfnamefont {M.~I.}\ \bibnamefont {Dykman}},\
  and\ \bibinfo {author} {\bibfnamefont {C.}~\bibnamefont {Stambaugh}},\
  }\bibfield  {title} {\bibinfo {title} {Paths of fluctuation induced
  switching},\ }\href {https://doi.org/10.1103/PhysRevLett.100.130602}
  {\bibfield  {journal} {\bibinfo  {journal} {Phys. Rev. Lett.}\ }\textbf
  {\bibinfo {volume} {100}},\ \bibinfo {pages} {130602} (\bibinfo {year}
  {2008})}\BibitemShut {NoStop}%
\bibitem [{\citenamefont {Gladrow}\ \emph {et~al.}(2021)\citenamefont
  {Gladrow}, \citenamefont {Keyser}, \citenamefont {Adhikari},\ and\
  \citenamefont {Kappler}}]{Gladrow2021}%
  \BibitemOpen
  \bibfield  {author} {\bibinfo {author} {\bibfnamefont {J.}~\bibnamefont
  {Gladrow}}, \bibinfo {author} {\bibfnamefont {U.~F.}\ \bibnamefont {Keyser}},
  \bibinfo {author} {\bibfnamefont {R.}~\bibnamefont {Adhikari}},\ and\
  \bibinfo {author} {\bibfnamefont {J.}~\bibnamefont {Kappler}},\ }\bibfield
  {title} {\bibinfo {title} {Experimental {{Measurement}} of {{Relative Path
  Probabilities}} and {{Stochastic Actions}}},\ }\href
  {https://doi.org/10.1103/PhysRevX.11.031022} {\bibfield  {journal} {\bibinfo
  {journal} {Phys. Rev. X}\ }\textbf {\bibinfo {volume} {11}},\ \bibinfo
  {pages} {031022} (\bibinfo {year} {2021})}\BibitemShut {NoStop}%
\bibitem [{\citenamefont {Smelyanskiy}\ and\ \citenamefont
  {Dykman}(1997)}]{Smelyanskiy1997}%
  \BibitemOpen
  \bibfield  {author} {\bibinfo {author} {\bibfnamefont {V.~N.}\ \bibnamefont
  {Smelyanskiy}}\ and\ \bibinfo {author} {\bibfnamefont {M.~I.}\ \bibnamefont
  {Dykman}},\ }\bibfield  {title} {\bibinfo {title} {Optimal control of large
  fluctuations},\ }\href {https://doi.org/10.1103/PhysRevE.55.2516} {\bibfield
  {journal} {\bibinfo  {journal} {Phys. Rev. E}\ }\textbf {\bibinfo {volume}
  {55}},\ \bibinfo {pages} {2516} (\bibinfo {year} {1997})}\BibitemShut
  {NoStop}%
\bibitem [{\citenamefont {Smelyanskiy}\ \emph {et~al.}(1997)\citenamefont
  {Smelyanskiy}, \citenamefont {Dykman}, \citenamefont {Rabitz},\ and\
  \citenamefont {Vugmeister}}]{Smelyanskiy1997b}%
  \BibitemOpen
  \bibfield  {author} {\bibinfo {author} {\bibfnamefont {V.~N.}\ \bibnamefont
  {Smelyanskiy}}, \bibinfo {author} {\bibfnamefont {M.~I.}\ \bibnamefont
  {Dykman}}, \bibinfo {author} {\bibfnamefont {H.}~\bibnamefont {Rabitz}},\
  and\ \bibinfo {author} {\bibfnamefont {B.~E.}\ \bibnamefont {Vugmeister}},\
  }\bibfield  {title} {\bibinfo {title} {Fluctuations, escape, and nucleation
  in driven systems: {{Logarithmic}} susceptibility},\ }\href
  {https://doi.org/10.1103/PhysRevLett.79.3113} {\bibfield  {journal} {\bibinfo
   {journal} {Phys. Rev. Lett.}\ }\textbf {\bibinfo {volume} {79}},\ \bibinfo
  {pages} {3113} (\bibinfo {year} {1997})}\BibitemShut {NoStop}%
\bibitem [{\citenamefont {Vugmeister}\ and\ \citenamefont
  {Rabitz}(1997)}]{Vugmeister1997a}%
  \BibitemOpen
  \bibfield  {author} {\bibinfo {author} {\bibfnamefont {B.~E.}\ \bibnamefont
  {Vugmeister}}\ and\ \bibinfo {author} {\bibfnamefont {H.}~\bibnamefont
  {Rabitz}},\ }\bibfield  {title} {\bibinfo {title} {Cooperating with
  nonequilibrium fluctuations through their optimal control},\ }\href@noop {}
  {\bibfield  {journal} {\bibinfo  {journal} {Phys. Rev. E}\ }\textbf {\bibinfo
  {volume} {55}},\ \bibinfo {pages} {2522} (\bibinfo {year}
  {1997})}\BibitemShut {NoStop}%
\bibitem [{\citenamefont {Smelyanskiy}\ \emph {et~al.}(1999)\citenamefont
  {Smelyanskiy}, \citenamefont {Dykman},\ and\ \citenamefont
  {Golding}}]{Smelyanskiy1999}%
  \BibitemOpen
  \bibfield  {author} {\bibinfo {author} {\bibfnamefont {V.~N.}\ \bibnamefont
  {Smelyanskiy}}, \bibinfo {author} {\bibfnamefont {M.~I.}\ \bibnamefont
  {Dykman}},\ and\ \bibinfo {author} {\bibfnamefont {B.}~\bibnamefont
  {Golding}},\ }\bibfield  {title} {\bibinfo {title} {Time oscillations of
  escape rates in periodically driven systems},\ }\href
  {https://doi.org/10.1103/PhysRevLett.82.3193} {\bibfield  {journal} {\bibinfo
   {journal} {Phys. Rev. Lett.}\ }\textbf {\bibinfo {volume} {82}},\ \bibinfo
  {pages} {3193} (\bibinfo {year} {1999})}\BibitemShut {NoStop}%
\bibitem [{\citenamefont {Lehmann}\ \emph {et~al.}(2000)\citenamefont
  {Lehmann}, \citenamefont {Reimann},\ and\ \citenamefont
  {H{\"a}nggi}}]{Lehmann2000}%
  \BibitemOpen
  \bibfield  {author} {\bibinfo {author} {\bibfnamefont {J.}~\bibnamefont
  {Lehmann}}, \bibinfo {author} {\bibfnamefont {P.}~\bibnamefont {Reimann}},\
  and\ \bibinfo {author} {\bibfnamefont {P.}~\bibnamefont {H{\"a}nggi}},\
  }\bibfield  {title} {\bibinfo {title} {Surmounting oscillating barriers},\
  }\href {https://doi.org/https://doi.org/10.1103/physrevlett.84.1639}
  {\bibfield  {journal} {\bibinfo  {journal} {Phys. Rev. Lett.}\ }\textbf
  {\bibinfo {volume} {84}},\ \bibinfo {pages} {1639} (\bibinfo {year}
  {2000})}\BibitemShut {NoStop}%
\bibitem [{\citenamefont {Maier}\ and\ \citenamefont
  {Stein}(2001)}]{Maier2001a}%
  \BibitemOpen
  \bibfield  {author} {\bibinfo {author} {\bibfnamefont {R.~S.}\ \bibnamefont
  {Maier}}\ and\ \bibinfo {author} {\bibfnamefont {D.~L.}\ \bibnamefont
  {Stein}},\ }\bibfield  {title} {\bibinfo {title} {Noise-activated escape from
  a sloshing potential well},\ }\href
  {https://doi.org/10.1103/PhysRevLett.86.3942} {\bibfield  {journal} {\bibinfo
   {journal} {Phys. Rev. Lett.}\ }\textbf {\bibinfo {volume} {86}},\ \bibinfo
  {pages} {3942} (\bibinfo {year} {2001})}\BibitemShut {NoStop}%
\bibitem [{\citenamefont {Dykman}\ and\ \citenamefont
  {Ryvkine}(2005)}]{Dykman2005a}%
  \BibitemOpen
  \bibfield  {author} {\bibinfo {author} {\bibfnamefont {M.~I.}\ \bibnamefont
  {Dykman}}\ and\ \bibinfo {author} {\bibfnamefont {D.}~\bibnamefont
  {Ryvkine}},\ }\bibfield  {title} {\bibinfo {title} {Activated escape of
  periodically modulated systems},\ }\href
  {https://doi.org/10.1103/PhysRevLett.94.070602} {\bibfield  {journal}
  {\bibinfo  {journal} {Phys. Rev. Lett.}\ }\textbf {\bibinfo {volume} {94}},\
  \bibinfo {pages} {070602} (\bibinfo {year} {2005})}\BibitemShut {NoStop}%
\bibitem [{\citenamefont {Garg}(1995)}]{Garg1995a}%
  \BibitemOpen
  \bibfield  {author} {\bibinfo {author} {\bibfnamefont {A.}~\bibnamefont
  {Garg}},\ }\bibfield  {title} {\bibinfo {title} {Escape-field distribution
  for escape from a metastable potential well subject to a steadily increasing
  bias field},\ }\href {https://doi.org/10.1103/PhysRevB.51.15592} {\bibfield
  {journal} {\bibinfo  {journal} {Phys. Rev. B}\ }\textbf {\bibinfo {volume}
  {51}},\ \bibinfo {pages} {15592} (\bibinfo {year} {1995})}\BibitemShut
  {NoStop}%
\bibitem [{\citenamefont {Wiesenfeld}\ \emph {et~al.}(1994)\citenamefont
  {Wiesenfeld}, \citenamefont {Pierson}, \citenamefont {Pantazelou},
  \citenamefont {Dames},\ and\ \citenamefont {Moss}}]{Wiesenfeld1994}%
  \BibitemOpen
  \bibfield  {author} {\bibinfo {author} {\bibfnamefont {K.}~\bibnamefont
  {Wiesenfeld}}, \bibinfo {author} {\bibfnamefont {D.}~\bibnamefont {Pierson}},
  \bibinfo {author} {\bibfnamefont {E.}~\bibnamefont {Pantazelou}}, \bibinfo
  {author} {\bibfnamefont {C.}~\bibnamefont {Dames}},\ and\ \bibinfo {author}
  {\bibfnamefont {F.}~\bibnamefont {Moss}},\ }\bibfield  {title} {\bibinfo
  {title} {Stochastic resonance on a circle},\ }\href
  {https://doi.org/10.1103/PhysRevLett.72.2125} {\bibfield  {journal} {\bibinfo
   {journal} {Phys. Rev. Lett.}\ }\textbf {\bibinfo {volume} {72}},\ \bibinfo
  {pages} {2125} (\bibinfo {year} {1994})}\BibitemShut {NoStop}%
\bibitem [{\citenamefont {Gingl}\ \emph {et~al.}(1995)\citenamefont {Gingl},
  \citenamefont {Kiss},\ and\ \citenamefont {Moss}}]{Gingl1995}%
  \BibitemOpen
  \bibfield  {author} {\bibinfo {author} {\bibfnamefont {Z.}~\bibnamefont
  {Gingl}}, \bibinfo {author} {\bibfnamefont {L.~B.}\ \bibnamefont {Kiss}},\
  and\ \bibinfo {author} {\bibfnamefont {F.}~\bibnamefont {Moss}},\ }\bibfield
  {title} {\bibinfo {title} {Non-{{Dynamical Stochastic Resonance}}: {{Theory}}
  and {{Experiments}} with {{White}} and {{Arbitrarily Coloured Noise}}},\
  }\href {https://doi.org/10.1209/0295-5075/29/3/001} {\bibfield  {journal}
  {\bibinfo  {journal} {Europhys. Lett.}\ }\textbf {\bibinfo {volume} {29}},\
  \bibinfo {pages} {191} (\bibinfo {year} {1995})}\BibitemShut {NoStop}%
\bibitem [{\citenamefont {Monod}\ \emph {et~al.}(1965)\citenamefont {Monod},
  \citenamefont {Wyman},\ and\ \citenamefont {Changeux}}]{Monod:1965}%
  \BibitemOpen
  \bibfield  {author} {\bibinfo {author} {\bibfnamefont {J.}~\bibnamefont
  {Monod}}, \bibinfo {author} {\bibfnamefont {J.}~\bibnamefont {Wyman}},\ and\
  \bibinfo {author} {\bibfnamefont {J.~P.}\ \bibnamefont {Changeux}},\
  }\bibfield  {title} {\bibinfo {title} {{On the nature of allosteric
  transitions: A plausible model}},\ }\href
  {https://doi.org/10.1016/s0022-2836(65)80285-6} {\bibfield  {journal}
  {\bibinfo  {journal} {J. Mol. Biol.}\ }\textbf {\bibinfo {volume} {12}},\
  \bibinfo {pages} {88} (\bibinfo {year} {1965})}\BibitemShut {NoStop}%
\bibitem [{\citenamefont {Koshland}\ \emph {et~al.}(1966)\citenamefont
  {Koshland}, \citenamefont {Némethy},\ and\ \citenamefont
  {Filmer}}]{Koshland:1966}%
  \BibitemOpen
  \bibfield  {author} {\bibinfo {author} {\bibfnamefont {D.~E.}\ \bibnamefont
  {Koshland}}, \bibinfo {author} {\bibfnamefont {G.}~\bibnamefont {Némethy}},\
  and\ \bibinfo {author} {\bibfnamefont {D.}~\bibnamefont {Filmer}},\
  }\bibfield  {title} {\bibinfo {title} {{Comparison of experimental binding
  data and theoretical models in proteins containing subunits}},\ }\href
  {https://doi.org/10.1021/bi00865a047} {\bibfield  {journal} {\bibinfo
  {journal} {Biochemistry}\ }\textbf {\bibinfo {volume} {5}},\ \bibinfo {pages}
  {365} (\bibinfo {year} {1966})}\BibitemShut {NoStop}%
\bibitem [{\citenamefont {Frauenfelder}\ \emph {et~al.}(1991)\citenamefont
  {Frauenfelder}, \citenamefont {Sligar},\ and\ \citenamefont
  {Wolynes}}]{Frauenfelder:1991}%
  \BibitemOpen
  \bibfield  {author} {\bibinfo {author} {\bibfnamefont {H.}~\bibnamefont
  {Frauenfelder}}, \bibinfo {author} {\bibfnamefont {S.~G.}\ \bibnamefont
  {Sligar}},\ and\ \bibinfo {author} {\bibfnamefont {P.~G.}\ \bibnamefont
  {Wolynes}},\ }\bibfield  {title} {\bibinfo {title} {{The energy landscapes
  and motions of proteins}},\ }\href {https://doi.org/10.1126/science.1749933}
  {\bibfield  {journal} {\bibinfo  {journal} {Science}\ }\textbf {\bibinfo
  {volume} {254}},\ \bibinfo {pages} {1598} (\bibinfo {year}
  {1991})}\BibitemShut {NoStop}%
\bibitem [{\citenamefont {Rousseau}\ and\ \citenamefont
  {Phillips}(2026)}]{Rousseau2026}%
  \BibitemOpen
  \bibfield  {author} {\bibinfo {author} {\bibfnamefont {R.~J.}\ \bibnamefont
  {Rousseau}}\ and\ \bibinfo {author} {\bibfnamefont {R.}~\bibnamefont
  {Phillips}},\ }\bibfield  {title} {\bibinfo {title} {Bifurcations and
  multistability in inducible three-gene toggle switch networks},\ }\href
  {https://doi.org/10.1103/vkqj-nszx} {\bibfield  {journal} {\bibinfo
  {journal} {Phys. Rev. E}\ }\textbf {\bibinfo {volume} {113}},\ \bibinfo
  {pages} {064408} (\bibinfo {year} {2026})}\BibitemShut {NoStop}%
\bibitem [{\citenamefont {Yang}\ \emph {et~al.}(2026)\citenamefont {Yang},
  \citenamefont {Rousseau}, \citenamefont {Mahdavi}, \citenamefont {Garcia},\
  and\ \citenamefont {Phillips}}]{YangRousseauMahdavi2026}%
  \BibitemOpen
  \bibfield  {author} {\bibinfo {author} {\bibfnamefont {Z.}~\bibnamefont
  {Yang}}, \bibinfo {author} {\bibfnamefont {R.~J.}\ \bibnamefont {Rousseau}},
  \bibinfo {author} {\bibfnamefont {S.~D.}\ \bibnamefont {Mahdavi}}, \bibinfo
  {author} {\bibfnamefont {H.~G.}\ \bibnamefont {Garcia}},\ and\ \bibinfo
  {author} {\bibfnamefont {R.}~\bibnamefont {Phillips}},\ }\bibfield  {title}
  {\bibinfo {title} {Dynamics of inducible genetic circuits},\ }\href
  {https://doi.org/10.1103/kzdj-53jf} {\bibfield  {journal} {\bibinfo
  {journal} {Phys. Rev. E}\ }\textbf {\bibinfo {volume} {113}},\ \bibinfo
  {pages} {044409} (\bibinfo {year} {2026})}\BibitemShut {NoStop}%
\bibitem [{\citenamefont {Hathcock}\ \emph {et~al.}(2023)\citenamefont
  {Hathcock}, \citenamefont {Yu}, \citenamefont {Mello}, \citenamefont {Amin},
  \citenamefont {Hazelbauer},\ and\ \citenamefont {Tu}}]{Tu2023}%
  \BibitemOpen
  \bibfield  {author} {\bibinfo {author} {\bibfnamefont {D.}~\bibnamefont
  {Hathcock}}, \bibinfo {author} {\bibfnamefont {Q.}~\bibnamefont {Yu}},
  \bibinfo {author} {\bibfnamefont {B.~A.}\ \bibnamefont {Mello}}, \bibinfo
  {author} {\bibfnamefont {D.~N.}\ \bibnamefont {Amin}}, \bibinfo {author}
  {\bibfnamefont {G.~L.}\ \bibnamefont {Hazelbauer}},\ and\ \bibinfo {author}
  {\bibfnamefont {Y.}~\bibnamefont {Tu}},\ }\bibfield  {title} {\bibinfo
  {title} {A nonequilibrium allosteric model for receptor-kinase complexes:
  {The} role of energy dissipation in chemotaxis signaling},\ }\href
  {https://doi.org/10.1073/pnas.2303115120} {\bibfield  {journal} {\bibinfo
  {journal} {Proc. Natl. Acad. Sci. U.S.A.}\ }\textbf {\bibinfo {volume}
  {120}},\ \bibinfo {pages} {e2303115120} (\bibinfo {year} {2023})}\BibitemShut
  {NoStop}%
\bibitem [{\citenamefont {Schoenlein}\ \emph {et~al.}(1991)\citenamefont
  {Schoenlein}, \citenamefont {Peteanu}, \citenamefont {Mathies},\ and\
  \citenamefont {Shank}}]{Schoenlein_rhodop}%
  \BibitemOpen
  \bibfield  {author} {\bibinfo {author} {\bibfnamefont {R.~W.}\ \bibnamefont
  {Schoenlein}}, \bibinfo {author} {\bibfnamefont {L.~A.}\ \bibnamefont
  {Peteanu}}, \bibinfo {author} {\bibfnamefont {R.~A.}\ \bibnamefont
  {Mathies}},\ and\ \bibinfo {author} {\bibfnamefont {C.~V.}\ \bibnamefont
  {Shank}},\ }\bibfield  {title} {\bibinfo {title} {The first step in vision:
  Femtosecond isomerization of rhodopsin},\ }\href
  {https://doi.org/10.1126/science.1925597} {\bibfield  {journal} {\bibinfo
  {journal} {Science}\ }\textbf {\bibinfo {volume} {254}},\ \bibinfo {pages}
  {412} (\bibinfo {year} {1991})}\BibitemShut {NoStop}%
\bibitem [{\citenamefont {Herrou}\ and\ \citenamefont
  {Crosson}(2011)}]{Herrou2011}%
  \BibitemOpen
  \bibfield  {author} {\bibinfo {author} {\bibfnamefont {J.}~\bibnamefont
  {Herrou}}\ and\ \bibinfo {author} {\bibfnamefont {S.}~\bibnamefont
  {Crosson}},\ }\bibfield  {title} {\bibinfo {title} {Function, structure and
  mechanism of bacterial photosensory {LOV} proteins},\ }\href
  {https://doi.org/10.1038/nrmicro2622} {\bibfield  {journal} {\bibinfo
  {journal} {Nature Reviews Microbiology}\ }\textbf {\bibinfo {volume} {9}},\
  \bibinfo {pages} {713} (\bibinfo {year} {2011})}\BibitemShut {NoStop}%
\bibitem [{\citenamefont {Dykman}\ and\ \citenamefont
  {Krivoglaz}(1979)}]{Dykman1979b}%
  \BibitemOpen
  \bibfield  {author} {\bibinfo {author} {\bibfnamefont {M.~I.}\ \bibnamefont
  {Dykman}}\ and\ \bibinfo {author} {\bibfnamefont {M.~A.}\ \bibnamefont
  {Krivoglaz}},\ }\bibfield  {title} {\bibinfo {title} {Theory of fluctuational
  transitions between the stable states of a non-linear oscillator},\
  }\href@noop {} {\bibfield  {journal} {\bibinfo  {journal} {Zh. Eksp. Teor.
  Fiz.}\ }\textbf {\bibinfo {volume} {77}},\ \bibinfo {pages} {60} (\bibinfo
  {year} {1979})}\BibitemShut {NoStop}%
\bibitem [{\citenamefont {Dykman}\ and\ \citenamefont
  {Krivoglaz}(1980)}]{Dykman1980}%
  \BibitemOpen
  \bibfield  {author} {\bibinfo {author} {\bibfnamefont {M.~I.}\ \bibnamefont
  {Dykman}}\ and\ \bibinfo {author} {\bibfnamefont {M.~A.}\ \bibnamefont
  {Krivoglaz}},\ }\bibfield  {title} {\bibinfo {title} {Fluctuations in
  non-linear systems near bifurcations corresponding to the appearance of new
  stable states},\ }\href {https://doi.org/10.1016/0378-4371(80)90010-2}
  {\bibfield  {journal} {\bibinfo  {journal} {Phys. A}\ }\textbf {\bibinfo
  {volume} {104}},\ \bibinfo {pages} {480} (\bibinfo {year}
  {1980})}\BibitemShut {NoStop}%
\bibitem [{\citenamefont {Knobloch}\ and\ \citenamefont
  {Wiesenfeld}(1983)}]{Knobloch1983}%
  \BibitemOpen
  \bibfield  {author} {\bibinfo {author} {\bibfnamefont {E.}~\bibnamefont
  {Knobloch}}\ and\ \bibinfo {author} {\bibfnamefont {K.~A.}\ \bibnamefont
  {Wiesenfeld}},\ }\bibfield  {title} {\bibinfo {title} {Bifurcations in
  fluctuating systems: The center-manifold approach},\ }\href
  {https://doi.org/10.1007/BF01018837} {\bibfield  {journal} {\bibinfo
  {journal} {J. Stat. Phys.}\ }\textbf {\bibinfo {volume} {33}},\ \bibinfo
  {pages} {611} (\bibinfo {year} {1983})}\BibitemShut {NoStop}%
\bibitem [{\citenamefont {Graham}\ and\ \citenamefont
  {T{\'e}l}(1987)}]{Graham1987a}%
  \BibitemOpen
  \bibfield  {author} {\bibinfo {author} {\bibfnamefont {R.}~\bibnamefont
  {Graham}}\ and\ \bibinfo {author} {\bibfnamefont {T.}~\bibnamefont
  {T{\'e}l}},\ }\bibfield  {title} {\bibinfo {title} {Nonequilibrium potentials
  for local codimension-2 bifurcations of dissipative flows},\ }\href
  {https://doi.org/10.1103/PhysRevA.35.1328} {\bibfield  {journal} {\bibinfo
  {journal} {Phys. Rev. A}\ }\textbf {\bibinfo {volume} {35}},\ \bibinfo
  {pages} {1328} (\bibinfo {year} {1987})}\BibitemShut {NoStop}%
\bibitem [{\citenamefont {Aldridge}\ and\ \citenamefont
  {Cleland}(2005)}]{Aldridge2005}%
  \BibitemOpen
  \bibfield  {author} {\bibinfo {author} {\bibfnamefont {J.~S.}\ \bibnamefont
  {Aldridge}}\ and\ \bibinfo {author} {\bibfnamefont {A.~N.}\ \bibnamefont
  {Cleland}},\ }\bibfield  {title} {\bibinfo {title} {Noise-enabled precision
  measurements of a duffing nanomechanical resonator},\ }\href
  {https://doi.org/10.1103/PhysRevLett.94.156403} {\bibfield  {journal}
  {\bibinfo  {journal} {Phys. Rev. Lett.}\ }\textbf {\bibinfo {volume} {94}},\
  \bibinfo {pages} {156403} (\bibinfo {year} {2005})}\BibitemShut {NoStop}%
\bibitem [{\citenamefont {Siddiqi}\ \emph {et~al.}(2005)\citenamefont
  {Siddiqi}, \citenamefont {Vijay}, \citenamefont {Pierre}, \citenamefont
  {Wilson}, \citenamefont {Frunzio}, \citenamefont {Metcalfe}, \citenamefont
  {Rigetti}, \citenamefont {Schoelkopf}, \citenamefont {Devoret}, \citenamefont
  {Vion},\ and\ \citenamefont {Esteve}}]{Siddiqi2005}%
  \BibitemOpen
  \bibfield  {author} {\bibinfo {author} {\bibfnamefont {I.}~\bibnamefont
  {Siddiqi}}, \bibinfo {author} {\bibfnamefont {R.}~\bibnamefont {Vijay}},
  \bibinfo {author} {\bibfnamefont {F.}~\bibnamefont {Pierre}}, \bibinfo
  {author} {\bibfnamefont {C.~M.}\ \bibnamefont {Wilson}}, \bibinfo {author}
  {\bibfnamefont {L.}~\bibnamefont {Frunzio}}, \bibinfo {author} {\bibfnamefont
  {M.}~\bibnamefont {Metcalfe}}, \bibinfo {author} {\bibfnamefont
  {C.}~\bibnamefont {Rigetti}}, \bibinfo {author} {\bibfnamefont {R.~J.}\
  \bibnamefont {Schoelkopf}}, \bibinfo {author} {\bibfnamefont {M.~H.}\
  \bibnamefont {Devoret}}, \bibinfo {author} {\bibfnamefont {D.}~\bibnamefont
  {Vion}},\ and\ \bibinfo {author} {\bibfnamefont {D.}~\bibnamefont {Esteve}},\
  }\bibfield  {title} {\bibinfo {title} {Direct observation of dynamical
  bifurcation between two driven oscillation states of a {Josephson}
  junction},\ }\href {https://doi.org/10.1103/PhysRevLett.94.027005} {\bibfield
   {journal} {\bibinfo  {journal} {Phys. Rev. Lett.}\ }\textbf {\bibinfo
  {volume} {94}},\ \bibinfo {pages} {027005} (\bibinfo {year}
  {2005})}\BibitemShut {NoStop}%
\bibitem [{\citenamefont {Stambaugh}\ and\ \citenamefont
  {Chan}(2006)}]{Stambaugh2006}%
  \BibitemOpen
  \bibfield  {author} {\bibinfo {author} {\bibfnamefont {C.}~\bibnamefont
  {Stambaugh}}\ and\ \bibinfo {author} {\bibfnamefont {H.~B.}\ \bibnamefont
  {Chan}},\ }\bibfield  {title} {\bibinfo {title} {Noise activated switching in
  a driven, nonlinear micromechanical oscillator},\ }\href
  {https://doi.org/10.1103/PhysRevB.73.172302} {\bibfield  {journal} {\bibinfo
  {journal} {Phys. Rev. B}\ }\textbf {\bibinfo {volume} {73}},\ \bibinfo
  {pages} {172302} (\bibinfo {year} {2006})}\BibitemShut {NoStop}%
\bibitem [{\citenamefont {Chan}\ and\ \citenamefont
  {Stambaugh}(2007)}]{Chan2007}%
  \BibitemOpen
  \bibfield  {author} {\bibinfo {author} {\bibfnamefont {H.~B.}\ \bibnamefont
  {Chan}}\ and\ \bibinfo {author} {\bibfnamefont {C.}~\bibnamefont
  {Stambaugh}},\ }\bibfield  {title} {\bibinfo {title} {Activation barrier
  scaling and crossover for noise-induced switching in micromechanical
  parametric oscillators},\ }\href
  {https://doi.org/10.1103/PhysRevLett.99.060601} {\bibfield  {journal}
  {\bibinfo  {journal} {Phys. Rev. Lett.}\ }\textbf {\bibinfo {volume} {99}},\
  \bibinfo {pages} {060601} (\bibinfo {year} {2007})}\BibitemShut {NoStop}%
\bibitem [{\citenamefont {Venstra}\ \emph {et~al.}(2013)\citenamefont
  {Venstra}, \citenamefont {Westra},\ and\ \citenamefont {{van der
  Zant}}}]{Venstra2013}%
  \BibitemOpen
  \bibfield  {author} {\bibinfo {author} {\bibfnamefont {W.~J.}\ \bibnamefont
  {Venstra}}, \bibinfo {author} {\bibfnamefont {H.~J.~R.}\ \bibnamefont
  {Westra}},\ and\ \bibinfo {author} {\bibfnamefont {H.~S.~J.}\ \bibnamefont
  {{van der Zant}}},\ }\bibfield  {title} {\bibinfo {title} {Stochastic
  switching of cantilever motion},\ }\href {https://doi.org/10.1038/ncomms3624}
  {\bibfield  {journal} {\bibinfo  {journal} {Nat. Commun.}\ }\textbf {\bibinfo
  {volume} {4}},\ \bibinfo {pages} {2624} (\bibinfo {year} {2013})}\BibitemShut
  {NoStop}%
\bibitem [{\citenamefont {Defoort}\ \emph {et~al.}(2015)\citenamefont
  {Defoort}, \citenamefont {Puller}, \citenamefont {Bourgeois}, \citenamefont
  {Pistolesi},\ and\ \citenamefont {Collin}}]{Defoort2015}%
  \BibitemOpen
  \bibfield  {author} {\bibinfo {author} {\bibfnamefont {M.}~\bibnamefont
  {Defoort}}, \bibinfo {author} {\bibfnamefont {V.}~\bibnamefont {Puller}},
  \bibinfo {author} {\bibfnamefont {O.}~\bibnamefont {Bourgeois}}, \bibinfo
  {author} {\bibfnamefont {F.}~\bibnamefont {Pistolesi}},\ and\ \bibinfo
  {author} {\bibfnamefont {E.}~\bibnamefont {Collin}},\ }\bibfield  {title}
  {\bibinfo {title} {Scaling laws for the bifurcation escape rate in a
  nanomechanical resonator},\ }\href
  {https://doi.org/10.1103/PhysRevE.92.050903} {\bibfield  {journal} {\bibinfo
  {journal} {Phys. Rev. E}\ }\textbf {\bibinfo {volume} {92}},\ \bibinfo
  {pages} {050903} (\bibinfo {year} {2015})}\BibitemShut {NoStop}%
\bibitem [{\citenamefont {Dolleman}\ \emph {et~al.}(2019)\citenamefont
  {Dolleman}, \citenamefont {Belardinelli}, \citenamefont {Houri},
  \citenamefont {{van der Zant}}, \citenamefont {Alijani},\ and\ \citenamefont
  {Steeneken}}]{Dolleman2019}%
  \BibitemOpen
  \bibfield  {author} {\bibinfo {author} {\bibfnamefont {R.~J.}\ \bibnamefont
  {Dolleman}}, \bibinfo {author} {\bibfnamefont {P.}~\bibnamefont
  {Belardinelli}}, \bibinfo {author} {\bibfnamefont {S.}~\bibnamefont {Houri}},
  \bibinfo {author} {\bibfnamefont {H.~S.~J.}\ \bibnamefont {{van der Zant}}},
  \bibinfo {author} {\bibfnamefont {F.}~\bibnamefont {Alijani}},\ and\ \bibinfo
  {author} {\bibfnamefont {P.~G.}\ \bibnamefont {Steeneken}},\ }\bibfield
  {title} {\bibinfo {title} {High-frequency stochastic switching of graphene
  resonators near room temperature},\ }\href
  {https://doi.org/10.1021/acs.nanolett.8b04862} {\bibfield  {journal}
  {\bibinfo  {journal} {Nano Lett.}\ }\textbf {\bibinfo {volume} {19}},\
  \bibinfo {pages} {1282} (\bibinfo {year} {2019})}\BibitemShut {NoStop}%
\bibitem [{\citenamefont {Freidlin}\ and\ \citenamefont
  {Wentzell}(1998)}]{Freidlin1998}%
  \BibitemOpen
  \bibfield  {author} {\bibinfo {author} {\bibfnamefont {M.~I.}\ \bibnamefont
  {Freidlin}}\ and\ \bibinfo {author} {\bibfnamefont {A.~D.}\ \bibnamefont
  {Wentzell}},\ }\href@noop {} {\emph {\bibinfo {title} {Random Perturbations
  of Dynamical Systems}}},\ \bibinfo {edition} {2nd}\ ed.\ (\bibinfo
  {publisher} {Springer-Verlag},\ \bibinfo {address} {New York},\ \bibinfo
  {year} {1998})\BibitemShut {NoStop}%
\bibitem [{\citenamefont {Graham}(1977)}]{Graham1977}%
  \BibitemOpen
  \bibfield  {author} {\bibinfo {author} {\bibfnamefont {R.}~\bibnamefont
  {Graham}},\ }\bibfield  {title} {\bibinfo {title} {Covariant formulation of
  nonequilibrium statistical thermodynamics},\ }\href
  {https://doi.org/10.1007/BF01570750} {\bibfield  {journal} {\bibinfo
  {journal} {Z Phys B-Condens. Matter}\ }\textbf {\bibinfo {volume} {26}},\
  \bibinfo {pages} {397} (\bibinfo {year} {1977})}\BibitemShut {NoStop}%
\bibitem [{\citenamefont {Maier}\ and\ \citenamefont
  {Stein}(1993{\natexlab{b}})}]{Maier1993a}%
  \BibitemOpen
  \bibfield  {author} {\bibinfo {author} {\bibfnamefont {R.~S.}\ \bibnamefont
  {Maier}}\ and\ \bibinfo {author} {\bibfnamefont {D.~L.}\ \bibnamefont
  {Stein}},\ }\bibfield  {title} {\bibinfo {title} {Escape problem for
  irreversible systems},\ }\href {https://doi.org/10.1103/PhysRevE.48.931}
  {\bibfield  {journal} {\bibinfo  {journal} {Phys. Rev. E}\ }\textbf {\bibinfo
  {volume} {48}},\ \bibinfo {pages} {931} (\bibinfo {year}
  {1993}{\natexlab{b}})}\BibitemShut {NoStop}%
\bibitem [{\citenamefont {Guckenheimer}\ and\ \citenamefont
  {Holmes}(1997)}]{Guckenheimer1997}%
  \BibitemOpen
  \bibfield  {author} {\bibinfo {author} {\bibfnamefont {J.}~\bibnamefont
  {Guckenheimer}}\ and\ \bibinfo {author} {\bibfnamefont {P.}~\bibnamefont
  {Holmes}},\ }\href@noop {} {\emph {\bibinfo {title} {Nonlinear Oscillators,
  Dynamical Systems and Bifurcations of Vector Fields}}}\ (\bibinfo
  {publisher} {Springer-Verlag},\ \bibinfo {address} {New York},\ \bibinfo
  {year} {1997})\BibitemShut {NoStop}%
\bibitem [{\citenamefont {Dykman}\ \emph {et~al.}(1997)\citenamefont {Dykman},
  \citenamefont {Rabitz}, \citenamefont {Smelyanskiy},\ and\ \citenamefont
  {Vugmeister}}]{Dykman1997a}%
  \BibitemOpen
  \bibfield  {author} {\bibinfo {author} {\bibfnamefont {M.~I.}\ \bibnamefont
  {Dykman}}, \bibinfo {author} {\bibfnamefont {H.}~\bibnamefont {Rabitz}},
  \bibinfo {author} {\bibfnamefont {V.~N.}\ \bibnamefont {Smelyanskiy}},\ and\
  \bibinfo {author} {\bibfnamefont {B.~E.}\ \bibnamefont {Vugmeister}},\
  }\bibfield  {title} {\bibinfo {title} {Resonant directed diffusion in
  nonadiabatically driven systems},\ }\href
  {https://doi.org/10.1103/PhysRevLett.79.1178} {\bibfield  {journal} {\bibinfo
   {journal} {Phys. Rev. Lett.}\ }\textbf {\bibinfo {volume} {79}},\ \bibinfo
  {pages} {1178} (\bibinfo {year} {1997})}\BibitemShut {NoStop}%
\bibitem [{\citenamefont {Luchinsky}\ \emph {et~al.}(1999)\citenamefont
  {Luchinsky}, \citenamefont {Mannella}, \citenamefont {McClintock},
  \citenamefont {Dykman},\ and\ \citenamefont {Smelyanskiy}}]{Luchinsky1999b}%
  \BibitemOpen
  \bibfield  {author} {\bibinfo {author} {\bibfnamefont {D.~G.}\ \bibnamefont
  {Luchinsky}}, \bibinfo {author} {\bibfnamefont {R.}~\bibnamefont {Mannella}},
  \bibinfo {author} {\bibfnamefont {P.~V.~E.}\ \bibnamefont {McClintock}},
  \bibinfo {author} {\bibfnamefont {M.~I.}\ \bibnamefont {Dykman}},\ and\
  \bibinfo {author} {\bibfnamefont {V.~N.}\ \bibnamefont {Smelyanskiy}},\
  }\bibfield  {title} {\bibinfo {title} {Thermally activated escape of driven
  systems: {{The}} activation energy},\ }\href
  {https://doi.org/10.1088/0305-4470/32/27/105} {\bibfield  {journal} {\bibinfo
   {journal} {J. Phys. A: Math. Gen.}\ }\textbf {\bibinfo {volume} {32}},\
  \bibinfo {pages} {L321} (\bibinfo {year} {1999})}\BibitemShut {NoStop}%
\bibitem [{\citenamefont {Maier}\ and\ \citenamefont
  {Stein}(1996)}]{Maier1996}%
  \BibitemOpen
  \bibfield  {author} {\bibinfo {author} {\bibfnamefont {R.~S.}\ \bibnamefont
  {Maier}}\ and\ \bibinfo {author} {\bibfnamefont {D.~L.}\ \bibnamefont
  {Stein}},\ }\bibfield  {title} {\bibinfo {title} {A scaling theory of
  bifurcations in the symmetric weak-noise escape problem},\ }\href
  {https://doi.org/10.1007/BF02183736} {\bibfield  {journal} {\bibinfo
  {journal} {J. Stat. Phys.}\ }\textbf {\bibinfo {volume} {83}},\ \bibinfo
  {pages} {291} (\bibinfo {year} {1996})}\BibitemShut {NoStop}%
\bibitem [{\citenamefont {Israeli}\ and\ \citenamefont
  {Assaf}(2020)}]{Israeli2020}%
  \BibitemOpen
  \bibfield  {author} {\bibinfo {author} {\bibfnamefont {T.}~\bibnamefont
  {Israeli}}\ and\ \bibinfo {author} {\bibfnamefont {M.}~\bibnamefont
  {Assaf}},\ }\bibfield  {title} {\bibinfo {title} {Population switching under
  a time-varying environment},\ }\href
  {https://doi.org/10.1103/PhysRevE.101.022109} {\bibfield  {journal} {\bibinfo
   {journal} {Phys. Rev. E}\ }\textbf {\bibinfo {volume} {101}},\ \bibinfo
  {pages} {022109} (\bibinfo {year} {2020})}\BibitemShut {NoStop}%
\bibitem [{\citenamefont {Assaf}\ \emph {et~al.}(2021)\citenamefont {Assaf},
  \citenamefont {Be'er},\ and\ \citenamefont {Roberts}}]{Assaf2021}%
  \BibitemOpen
  \bibfield  {author} {\bibinfo {author} {\bibfnamefont {M.}~\bibnamefont
  {Assaf}}, \bibinfo {author} {\bibfnamefont {S.}~\bibnamefont {Be'er}},\ and\
  \bibinfo {author} {\bibfnamefont {E.}~\bibnamefont {Roberts}},\ }\bibfield
  {title} {\bibinfo {title} {Reconstructing an epigenetic landscape using a
  genetic pulling approach},\ }\href
  {https://doi.org/10.1103/PhysRevE.103.062404} {\bibfield  {journal} {\bibinfo
   {journal} {Phys. Rev. E}\ }\textbf {\bibinfo {volume} {103}},\ \bibinfo
  {pages} {062404} (\bibinfo {year} {2021})}\BibitemShut {NoStop}%
\bibitem [{\citenamefont {Hottovy}\ \emph {et~al.}(2015)\citenamefont
  {Hottovy}, \citenamefont {McDaniel}, \citenamefont {Volpe},\ and\
  \citenamefont {Wehr}}]{Hottovy2015}%
  \BibitemOpen
  \bibfield  {author} {\bibinfo {author} {\bibfnamefont {S.}~\bibnamefont
  {Hottovy}}, \bibinfo {author} {\bibfnamefont {A.}~\bibnamefont {McDaniel}},
  \bibinfo {author} {\bibfnamefont {G.}~\bibnamefont {Volpe}},\ and\ \bibinfo
  {author} {\bibfnamefont {J.}~\bibnamefont {Wehr}},\ }\bibfield  {title}
  {\bibinfo {title} {The {{Smoluchowski-Kramers Limit}} of {{Stochastic
  Differential Equations}} with {{Arbitrary State-Dependent Friction}}},\
  }\href {https://doi.org/10.1007/s00220-014-2233-4} {\bibfield  {journal}
  {\bibinfo  {journal} {Commun. Math. Phys.}\ }\textbf {\bibinfo {volume}
  {336}},\ \bibinfo {pages} {1259} (\bibinfo {year} {2015})}\BibitemShut
  {NoStop}%
\bibitem [{\citenamefont {Vossel}\ \emph {et~al.}(2025)\citenamefont {Vossel},
  \citenamefont {de~Groot},\ and\ \citenamefont {Godec}}]{Vossel:2025}%
  \BibitemOpen
  \bibfield  {author} {\bibinfo {author} {\bibfnamefont {M.}~\bibnamefont
  {Vossel}}, \bibinfo {author} {\bibfnamefont {B.~L.}\ \bibnamefont
  {de~Groot}},\ and\ \bibinfo {author} {\bibfnamefont {A.~c.~v.}\ \bibnamefont
  {Godec}},\ }\bibfield  {title} {\bibinfo {title} {Allosteric lever: Toward a
  principle of specific allosteric response},\ }\href
  {https://doi.org/10.1103/wv2k-676p} {\bibfield  {journal} {\bibinfo
  {journal} {Phys. Rev. X}\ }\textbf {\bibinfo {volume} {15}},\ \bibinfo
  {pages} {021097} (\bibinfo {year} {2025})}\BibitemShut {NoStop}%
\bibitem [{\citenamefont {Flechsig}(2017)}]{Flechsig:2017}%
  \BibitemOpen
  \bibfield  {author} {\bibinfo {author} {\bibfnamefont {H.}~\bibnamefont
  {Flechsig}},\ }\bibfield  {title} {\bibinfo {title} {{Design of elastic
  networks with evolutionary optimized long-range communication as mechanical
  models of allosteric proteins}},\ }\href
  {https://doi.org/10.1016/j.bpj.2017.06.043} {\bibfield  {journal} {\bibinfo
  {journal} {Biophys. J.}\ }\textbf {\bibinfo {volume} {113}},\ \bibinfo
  {pages} {558} (\bibinfo {year} {2017})}\BibitemShut {NoStop}%
\bibitem [{\citenamefont {Rocks}\ \emph {et~al.}(2017)\citenamefont {Rocks},
  \citenamefont {Pashine}, \citenamefont {Bischofberger}, \citenamefont
  {Goodrich}, \citenamefont {Liu},\ and\ \citenamefont {Nagel}}]{Rocks:2017}%
  \BibitemOpen
  \bibfield  {author} {\bibinfo {author} {\bibfnamefont {J.~W.}\ \bibnamefont
  {Rocks}}, \bibinfo {author} {\bibfnamefont {N.}~\bibnamefont {Pashine}},
  \bibinfo {author} {\bibfnamefont {I.}~\bibnamefont {Bischofberger}}, \bibinfo
  {author} {\bibfnamefont {C.~P.}\ \bibnamefont {Goodrich}}, \bibinfo {author}
  {\bibfnamefont {A.~J.}\ \bibnamefont {Liu}},\ and\ \bibinfo {author}
  {\bibfnamefont {S.~R.}\ \bibnamefont {Nagel}},\ }\bibfield  {title} {\bibinfo
  {title} {{Designing allostery-inspired response in mechanical networks}},\
  }\href {https://doi.org/10.1073/pnas.1612139114} {\bibfield  {journal}
  {\bibinfo  {journal} {Proc. Natl. Acad. Sci. U.S.A.}\ }\textbf {\bibinfo
  {volume} {114}},\ \bibinfo {pages} {2520} (\bibinfo {year}
  {2017})}\BibitemShut {NoStop}%
\bibitem [{\citenamefont {Rocks}\ \emph {et~al.}(2024)\citenamefont {Rocks},
  \citenamefont {Katifori},\ and\ \citenamefont {Liu}}]{Rocks:2024}%
  \BibitemOpen
  \bibfield  {author} {\bibinfo {author} {\bibfnamefont {J.~W.}\ \bibnamefont
  {Rocks}}, \bibinfo {author} {\bibfnamefont {E.}~\bibnamefont {Katifori}},\
  and\ \bibinfo {author} {\bibfnamefont {A.~J.}\ \bibnamefont {Liu}},\ }\href
  {https://arxiv.org/abs/2401.13861} {\bibinfo {title} {Topological
  characterization of the continuum of allosteric response}} (\bibinfo {year}
  {2024}),\ \Eprint {https://arxiv.org/abs/2401.13861} {arXiv:2401.13861
  [cond-mat.soft]} \BibitemShut {NoStop}%
\bibitem [{\citenamefont {Pisanty}\ \emph {et~al.}(2025)\citenamefont
  {Pisanty}, \citenamefont {Andrejevic}, \citenamefont {Liu},\ and\
  \citenamefont {Nagel}}]{Pisanty:2025}%
  \BibitemOpen
  \bibfield  {author} {\bibinfo {author} {\bibfnamefont {B.}~\bibnamefont
  {Pisanty}}, \bibinfo {author} {\bibfnamefont {J.}~\bibnamefont {Andrejevic}},
  \bibinfo {author} {\bibfnamefont {A.~J.}\ \bibnamefont {Liu}},\ and\ \bibinfo
  {author} {\bibfnamefont {S.~R.}\ \bibnamefont {Nagel}},\ }\href
  {https://arxiv.org/abs/2509.20560} {\bibinfo {title} {Cooperative function
  with thermal fluctuations in mechanical networks}} (\bibinfo {year} {2025}),\
  \Eprint {https://arxiv.org/abs/2509.20560} {arXiv:2509.20560 [cond-mat.soft]}
  \BibitemShut {NoStop}%
\bibitem [{\citenamefont {Palczewski}\ \emph {et~al.}(2000)\citenamefont
  {Palczewski}, \citenamefont {Kumasaka}, \citenamefont {Hori}, \citenamefont
  {Behnke}, \citenamefont {Motoshima}, \citenamefont {Fox}, \citenamefont
  {Le~Trong}, \citenamefont {Teller}, \citenamefont {Okada}, \citenamefont
  {Stenkamp}, \citenamefont {Yamamoto},\ and\ \citenamefont
  {Miyano}}]{Palczewski_rhodopcrystal}%
  \BibitemOpen
  \bibfield  {author} {\bibinfo {author} {\bibfnamefont {K.}~\bibnamefont
  {Palczewski}}, \bibinfo {author} {\bibfnamefont {T.}~\bibnamefont
  {Kumasaka}}, \bibinfo {author} {\bibfnamefont {T.}~\bibnamefont {Hori}},
  \bibinfo {author} {\bibfnamefont {C.~A.}\ \bibnamefont {Behnke}}, \bibinfo
  {author} {\bibfnamefont {H.}~\bibnamefont {Motoshima}}, \bibinfo {author}
  {\bibfnamefont {B.~A.}\ \bibnamefont {Fox}}, \bibinfo {author} {\bibfnamefont
  {I.}~\bibnamefont {Le~Trong}}, \bibinfo {author} {\bibfnamefont {D.~C.}\
  \bibnamefont {Teller}}, \bibinfo {author} {\bibfnamefont {T.}~\bibnamefont
  {Okada}}, \bibinfo {author} {\bibfnamefont {R.~E.}\ \bibnamefont {Stenkamp}},
  \bibinfo {author} {\bibfnamefont {M.}~\bibnamefont {Yamamoto}},\ and\
  \bibinfo {author} {\bibfnamefont {M.}~\bibnamefont {Miyano}},\ }\bibfield
  {title} {\bibinfo {title} {Crystal structure of rhodopsin: A g
  protein-coupled receptor},\ }\href
  {https://doi.org/10.1126/science.289.5480.739} {\bibfield  {journal}
  {\bibinfo  {journal} {Science}\ }\textbf {\bibinfo {volume} {289}},\ \bibinfo
  {pages} {739} (\bibinfo {year} {2000})}\BibitemShut {NoStop}%
\bibitem [{\citenamefont {Vrabioiu}\ \emph {et~al.}(2026)\citenamefont
  {Vrabioiu}, \citenamefont {Hosu},\ and\ \citenamefont
  {Samuel}}]{Vrabioiu2026}%
  \BibitemOpen
  \bibfield  {author} {\bibinfo {author} {\bibfnamefont {A.~M.}\ \bibnamefont
  {Vrabioiu}}, \bibinfo {author} {\bibfnamefont {B.~G.}\ \bibnamefont {Hosu}},\
  and\ \bibinfo {author} {\bibfnamefont {A.~D.~T.}\ \bibnamefont {Samuel}},\
  }\bibfield  {title} {\bibinfo {title} {The dynamic response of the bacterial
  flagellar motor to its direct intracellular input signal},\ }\href
  {https://doi.org/10.1073/pnas.2516278123} {\bibfield  {journal} {\bibinfo
  {journal} {Proc. Natl. Acad. Sci. U.S.A.}\ }\textbf {\bibinfo {volume}
  {123}},\ \bibinfo {pages} {e2516278123} (\bibinfo {year} {2026})}\BibitemShut
  {NoStop}%
\end{thebibliography}

%

\end{document}